\documentclass[letterpaper]{article} % DO NOT CHANGE THIS
\usepackage{aaai2027}  % DO NOT CHANGE THIS
\usepackage[hyphens]{url}  % DO NOT CHANGE THIS
\usepackage{graphicx} % DO NOT CHANGE THIS
\usepackage{natbib}  % DO NOT CHANGE THIS AND DO NOT ADD ANY OPTIONS TO IT
\usepackage{caption} % DO NOT CHANGE THIS AND DO NOT ADD ANY OPTIONS TO IT
\usepackage{algorithm}
\usepackage{algorithmic}

\usepackage{newfloat}
\usepackage{listings}
\DeclareCaptionStyle{ruled}{labelfont=normalfont,labelsep=colon,strut=off} % DO NOT CHANGE THIS
\floatstyle{ruled}
\newfloat{listing}{tb}{lst}{}
\floatname{listing}{Listing}

\usepackage{booktabs}

\title{AnalogTriage: Repair-Routing Orchestration for \\
  Analog Circuit Generation with LLM Agents}
\author{
    Yundeng Li\textsuperscript{\rm 1},
    Yuxin Zhao\textsuperscript{\rm 1},
    Zhiqin Zhang\textsuperscript{\rm 1},
    Zhuoyi Lin\textsuperscript{\rm 2},
    Zhiguang Cao\textsuperscript{\rm 1}
}

\affiliations{
    \textsuperscript{\rm 1}School of Computing and Information Systems, Singapore Management University, Singapore\\
    \textsuperscript{\rm 2}Institute of Advanced Intelligence and Computing, A*STAR\\
    yundeng001@e.ntu.edu.sg,
    \{yuxinzhao, zhiqinzhang, zgcao\}@smu.edu.sg, 
    lin\_zhuoyi@a-star.edu.sg
}

\begin{document}

\maketitle

\begin{abstract}
Natural-language analog-circuit generation must choose both a valid topology and continuous device values, yet simulator-based functional checkers often return only sparse verdicts. Domain-specific analog-design agents, including AnalogCoder-Pro, combine simulator feedback with generative and optimization loops. General-purpose frontier coding agents such as Claude Code and Codex provide broad tool use without analog-specific diagnostics. Across both classes, simulator feedback drives iteration without a checker-aligned policy for choosing numerical repair, localized netlist editing, or broader topology repair.
We present AnalogTriage, a checker-aligned repair-routing framework for orchestrating agentic analog-circuit generation.
Its verified numerical-repair path searches continuous device values at fixed topology and accepts a repair only after the official checker re-evaluates the materialized circuit. For validated device-level families, checker-aligned generated probing (ProbGen) translates checker semantics into graded functional measurements, which are combined with operating-point facts to guide generative fallbacks.
The router sends proxy-feasible misses to localized editing and other unresolved failures to broader bias or topology repair.
On 60 candidate-paired PhyChip starts, AnalogTriage passes 38 circuits,
compared with 18 for AnalogPro. Independent replay verifies every additional
pass as a fixed-topology numerical repair. On the eight-family AnalogCoder
headroom slice, AnalogTriage reaches a 100\% official-checker pass rate,
compared with 66.3\% for direct Codex. On strict PhyChip, it reaches 100\%
Pass@1, compared with 81.3\%. AnalogTriage reports under one-tenth as many
provider tokens as Direct Codex in both matched-backbone campaigns.
\end{abstract}

\begin{links}
    \link{Code}{https://github.com/jellyfish-caption/AnalogTriage}
\end{links}

\section{Introduction}
\label{sec:introduction}

Analog circuit synthesis requires joint reasoning over structural and numerical decisions ~\cite{gielen2000analogcad,rutenbar2007hierarchical}. Structural decisions determine circuit topology, including signal paths, feedback connections, and biasing structures. Numerical decisions set continuous device parameters, operating regions, and performance margins. Automated synthesis methods have therefore explored circuit topologies and device parameters together~\cite{mcconaghy2007multitopology,zhao2020topology}. This coupling makes post-generation repair ambiguous. Two candidates may receive the same official-checker verdict even though one needs only a resistor-value adjustment and the other requires a topological change. The next repair action must determine which part of the failed circuit can be preserved in the next revision.

\begin{figure}[t]
\centering
\includegraphics[width=\columnwidth]{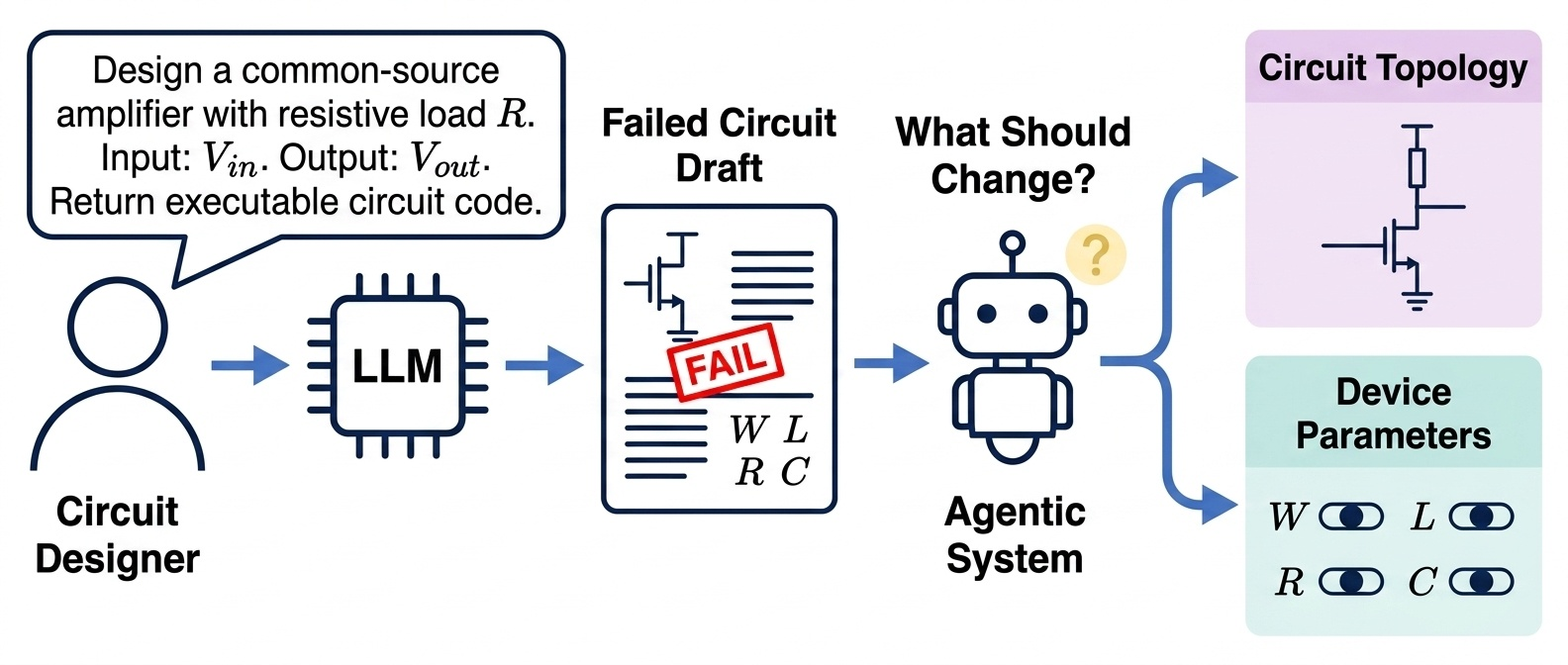}
\caption{A general-purpose coding-agent harness can revise a failed circuit,
but a sparse checker verdict leaves the repair target unresolved: device
values or topology.}
\label{fig:intro-motivation}
\end{figure}

Learning-based analog automation has addressed parts of this coupled search
under different topology assumptions. Sizing systems learn policies or black-box proposal
models over fixed
topologies~\cite{settaluri2020autockt,budak2021dnnopt,budak2023apostle},
while topology generators learn circuit graphs or sequences from design
specifications~\cite{dong2023cktgnn,chang2024lamagic,chang2025lamagic2,gao2025analoggenie}.
At the workflow level, large language model (LLM) agents place circuit generation inside executable loops with simulators and design tools.
AnalogCoder \cite{lai2025analogcoder} translates natural-language specifications into Simulation
Program with Integrated Circuit Emphasis (SPICE) or Python programs. AnalogCoder-Pro \cite{lai2026analogcoderpro} combines simulation, circuit tools, multimodal feedback, and
numerical optimization.
AnalogAgent~\cite{bao2026analogagent} separates generation, optimization, and knowledge
curation across agents. 

General-purpose LLM coding
agents such as Codex and Claude Code can edit files and execute tools in iterative workspaces~\cite{openai2025codex,anthropic2025claudecode}. Circuit-specific and general-purpose agents therefore support iterative circuit design by generating, simulating, and revising circuits. Figure~\ref{fig:intro-motivation} illustrates what these workflows leave unresolved. A general-purpose coding agent can inspect the circuit, execute the checker, and revise the artifact. Tool access alone does not identify the repair class.

The post-failure choice remains implicit in current circuit-agent workflows even when simulator feedback is available~\cite{lai2026analogcoderpro,bao2026analogagent}. A failed candidate may require fixed-topology value repair, a localized netlist edit, or a broader topology change. A checker-aligned repair policy must satisfy three requirements. First, it must determine whether the existing topology admits a value repair before requesting a circuit rewrite. Second, an optimization proxy can guide this test but cannot authorize acceptance because proxy feasibility and functional correctness may disagree. Third, if bounded search remains unresolved, the generative fallback needs measured evidence about the violated condition and its margin, while the search state determines the permitted edit scope. Together, these requirements connect failure diagnosis to the next repair action.

AnalogTriage is a checker-aligned repair-routing framework for agentic analog-circuit generation. It runs the official checker, searches the failed candidate at fixed
topology, and commits a numerical repair only after an isolated checker
replay. Proxy-feasible candidates receive a localized editing request.
Candidates unresolved by bounded search receive a broader structural repair
request. Path-specific deterministic evidence constrains these fallbacks:
validated device-level families use ProbGen criteria and operating-point facts,
while behavioral families use handwritten transient margins. Every revision
returns to the same official checker. In developing this system, we make three
contributions:

\begin{enumerate}
    \item \textbf{Verified numerical repair.} We search registered continuous
    variables at fixed topology and commit the resulting values only after an
    isolated official-checker replay.
    \item \textbf{Checker-derived evidence.} ProbGen produces executable,
    graded measurements from registered checkers and freezes them after
    disjoint checker-labeled validation. The routed fallbacks use these facts
    with operating-point evidence during downstream repair attempts.
    \item \textbf{Failure-aware repair routing.} We map the search state to
    numerical commitment, localized editing, or structural regeneration.
    Generated revisions return to the official checker. This policy separates
    guidance from acceptance.
\end{enumerate}

We evaluate AnalogTriage on AnalogCoder and PhyChip. In independent matched-backbone comparisons, AnalogTriage reaches 100\% on the eight-family AnalogCoder headroom slice and 100\% strict Pass@1 on PhyChip, compared with 66.3\% and 81.3\% for direct Codex, respectively. Its provider-reported token totals are more than an order of magnitude lower than those of direct Codex
on both benchmarks. When the backbone leaves task headroom, AnalogTriage also achieves higher official-checker pass rates than AnalogPro on both benchmarks. With GPT-5.4-mini, its recorded token use is lower than AnalogPro on both benchmarks; with GPT-5.6 Sol (High), the two workflows are comparable (Table~\ref{tab:main-system}).

\section{Related Work}
\label{sec:related-work}

\paragraph{Specification-driven circuit generation.}
Classical analog computer-aided design treats topology selection and device
sizing as coupled decisions, using hierarchical search or explicit topology
construction to evaluate many
structures~\cite{gielen2000analogcad,rutenbar2007hierarchical,mcconaghy2007multitopology,zhao2020topology}. Bayesian optimization reduces the number of evaluations required within the search loop \cite{lyu2018batch}, and graph-based surrogate models similarly accelerate exploration by replacing expensive simulation with learned approximations \cite{shahane2023graph}. 
Learned generators go further, changing the representation of the space being explored. CktGNN generates
graph-structured operational amplifiers and sizes them, LaMAGIC maps numerical
specifications to power-converter topologies, and AnalogGenie learns sequence
representations for broader topology
discovery~\cite{dong2023cktgnn,chang2024lamagic,gao2025analoggenie}.
Language-model systems also emit executable artifacts or organize expert design
steps. SPICEPilot studies SPICE generation and simulation, Artisan structures
operational-amplifier design around domain-specific reasoning, AnalogXpert
generates subcircuit-level SPICE with proofreading, and AnalogCoder produces
simulator-ready circuit programs without task-specific
training~\cite{vungarala2024spicepilot,chen2024artisan,zhang2025analogxpert,lai2025analogcoder}.
AMSnet-KG retrieves annotated subcircuits, applies Bayesian sizing, and feeds
simulation results back to the model~\cite{shi2025amsnetkg}.

\paragraph{Simulator-guided sizing and circuit agents.}
Fixed-topology optimization uses simulators as objective evaluators. AutoCkt
applies reinforcement learning to schematic and post-layout sizing; GCN-RL
transfers graph-based policies across circuits and technologies; DNN-Opt and
APOSTLE learn black-box proposal mechanisms; and circuit-attention policies
target sizing under process
variation~\cite{settaluri2020autockt,wang2020gcnrl,budak2021dnnopt,budak2023apostle,li2021circuitattention}.
ADO-LLM couples in-context design proposals with Bayesian
optimization~\cite{yin2024adollm}. Circuit agents combine generation with
simulator-guided revision. AnalogCoder-Pro uses simulation, circuit tools,
waveform feedback, and numerical optimization, while AnalogAgent
assigns generation, optimization, and design memory to specialized
agents~\cite{lai2026analogcoderpro,bao2026analogagent}.

\paragraph{General-purpose coding agents.}
General agent architectures provide reusable patterns for execution-guided workflows. ReAct interleaves reasoning with environment actions, Reflexion carries verbal feedback across trials, and CodeAct uses executable code as action space~\cite{yao2023react,shinn2023reflexion,wang2024codeact}. In program repair, Self-Debug \cite{chen2024teaching} and CRITIC \cite{gou2023critic} ground revisions in execution results or tool evidence, while \citet{olausson2024self}
  show that repair gains depend on failure cases and feedback quality. Repository-scale studies identify codebase localization, interaction design, executable tests, and patch validation as central to repair workflows~\cite{jimenez2024swebench,yang2024sweagent,xia2025demystifying}.
Deployed systems such as Codex and Claude Code expose file editing, command execution, and testing in general
workspaces~\cite{openai2025codex,anthropic2025claudecode}.
AnalogTriage complements prior work with failure-aware repair routing
between fixed-topology search and generative revision.

\section{AnalogTriage}
\label{sec:method}

\begin{figure*}[t]
\centering
\includegraphics[width=\textwidth]{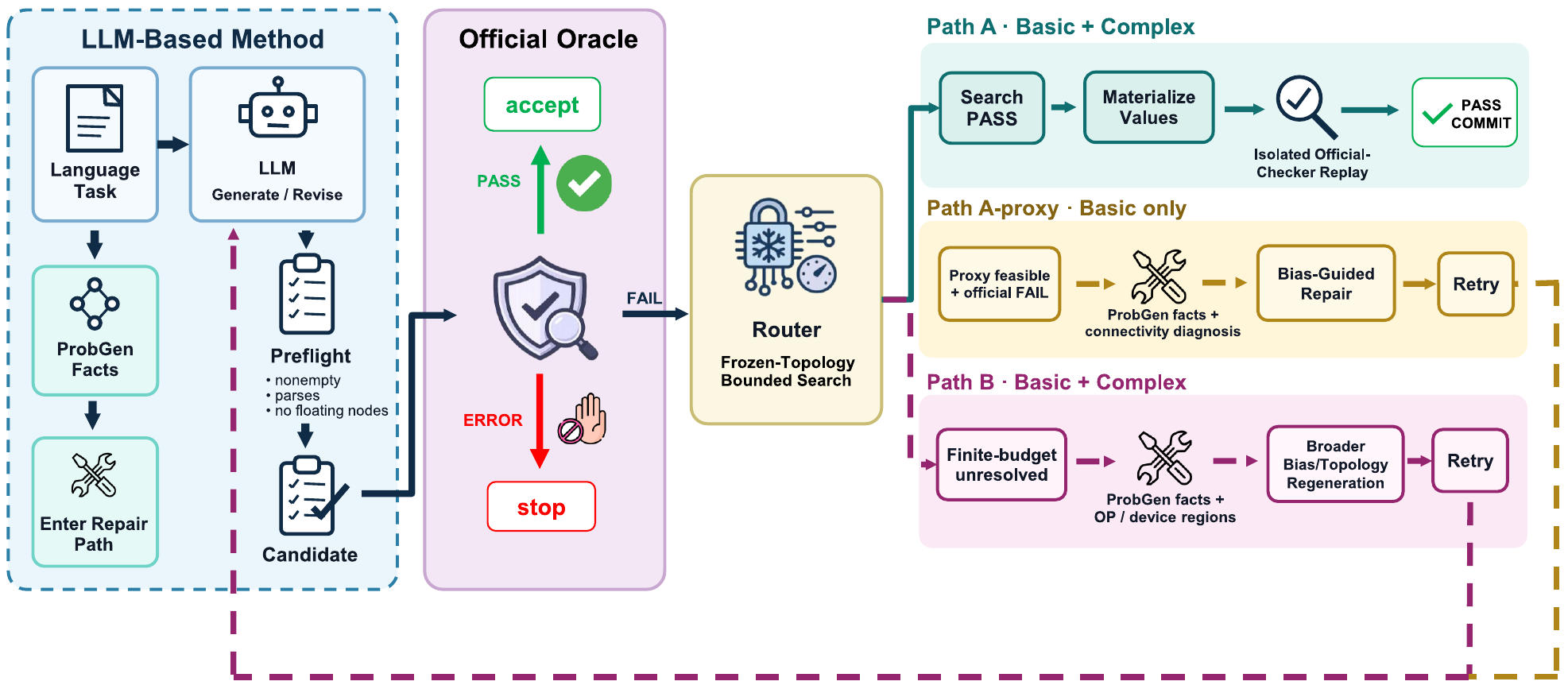}
\caption{\textbf{AnalogTriage separates repair guidance from acceptance.}
The official checker accepts a candidate or
  sends it to frozen-topology
  search. Path A commits values only after an
  isolated official-checker
  replay. Solid arrows trace forward execution and
  verified commitment; dashed
  arrows trace Path A-proxy and Path B fallbacks
  to the LLM before checker
  re-entry.}
\label{fig:analogtriage-overview}
\end{figure*}

AnalogTriage routes a failed circuit according to whether its fixed topology
admits a verified numerical repair. Unresolved candidates receive circuit
evidence and a path-specific generative instruction. The hierarchy preserves
working structure when search suffices and reserves broader edits for unresolved cases.
Figure~\ref{fig:analogtriage-overview} places the official checker between
candidate generation and routing. A checked \textsc{Pass} exits the loop,
while a checked \textsc{Fail} enters frozen-topology search.

\begin{figure*}[t]
\centering
\includegraphics[width=\textwidth]{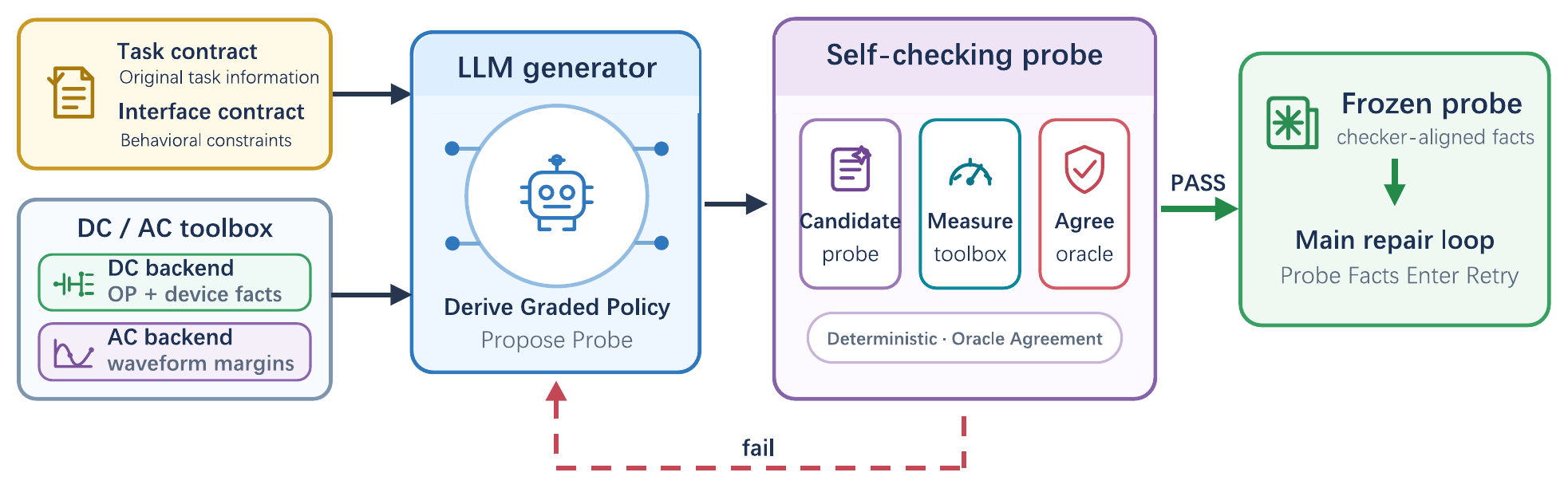}
\caption{\textbf{ProbGen freezes checker-agreeing probes before runtime.}
The offline generator combines a task contract
  with fixed direct-current and
  alternating-current measurement interfaces.
  Checker-agreeing probes follow
  the solid path into the runtime repair loop; the
  dashed path returns probes
  that fail deterministic checker-agreement tests
  to generation.}
\label{fig:probgen-workflow}
\end{figure*}

\subsection{Checkers Define Commitment}
\label{sec:method-oracle}

For task family $s$, let a candidate be $C=(T,\theta)$, where $T$ contains
devices and connections and $\theta$ contains registered continuous values.
The official task checker $O_s$ defines both the state space and the sole
acceptance rule:
\begin{equation}
\begin{array}{c}
O_s(C)\in\{\mathsf{PASS},\mathsf{FAIL},\mathsf{ERROR}\},\\[2pt]
\mathrm{Accept}_s(C)=1\ \Longleftrightarrow\ O_s(C)=\mathsf{PASS}.
\end{array}
\label{eq:oracle-commit}
\end{equation}
Artifact extraction and preflight validation precede $O_s$; empty code, syntax
or preflight runtime errors, detected floating nodes, and failures before an
official-checker verdict remain outside repair routing. The first $O_s$ call
decides whether to repair
because task-specific functional acceptance and the all-MOS-saturation search
proxy are non-equivalent: a checker-valid circuit may contain devices outside
saturation, while a proxy-feasible circuit may fail its testbench.
Putting the proxy first can send a checker-valid but proxy-infeasible candidate
into unnecessary repair. Under this \emph{oracle-first} rule, \textsc{Pass}
exits unchanged,
\textsc{Fail} activates search and diagnostics, and a checker crash remains
\textsc{Error}; after materialization, an isolated $O_s$ replay controls
commitment.

\subsection{Search Selects the Route}
\label{sec:method-routing}

After an official-checker failure, AnalogTriage freezes $T$ and applies the
task family's registered differential-evolution search over
$\theta$~\cite{storn1997differential}. Each registration fixes variables,
bounds, objective, budget, and seed. Let
$C^\star=(T,\theta_s^\star)$ denote the best search candidate and
$\widetilde C^\star$ its materialized independent replay. Here, $\mathcal B$
contains the \textit{Basic} MOS families, which use the shared DC operating-region loss
$\mathcal L_{\mathrm{op}}$; \textit{Complex} denotes the evaluated behavioral families,
which use task-specific transient-margin objectives. AnalogTriage uses proxy
threshold $\tau=10^{-3}$ and assigns the route
\begin{equation}
\rho_s(C)=
\left\{
\begin{array}{ll}
A, & O_s(C^\star)=O_s(\widetilde C^\star)=\mathsf{PASS},\\[2pt]
A_{\mathrm{proxy}}, &
\begin{array}{l}
s\in\mathcal B,\ O_s(C^\star)=\mathsf{FAIL},\\[-1pt]
\mathcal L_{\mathrm{op}}(\theta_s^\star)<\tau,
\end{array}\\[8pt]
B, &
\begin{array}{l}
O_s(C^\star)=\mathsf{FAIL},\\[-1pt]
s\notin\mathcal B\ \lor\
\mathcal L_{\mathrm{op}}(\theta_s^\star)\geq\tau,
\end{array}\\[8pt]
\bot, &
\begin{array}{l}
\mbox{materialized-replay mismatch}\\[-1pt]
\mbox{or execution error}.
\end{array}
\end{array}
\right.
\label{eq:route}
\end{equation}
Equation~\ref{eq:route} commits Path A only when both $C^\star$ and
$\widetilde C^\star$ return $\mathsf{PASS}$ under $O_s$. For Basic tasks,
Path A-proxy records checker-failing but proxy-feasible biasing and selects
localized editing that preserves viable biasing; Path B records a
proxy-infeasible bounded miss and permits broader bias or topology repair.
Separating these states retains the bias-feasibility evidence used to select
the edit scope. For Complex tasks, unsuccessful searches lead to Path~B because these tasks have no separate proxy state. Checker verdicts and
registered search states determine the reported route; connectivity changes
only the fallback payload. The symbol $\bot$ covers a materialized-replay
mismatch or an execution error during materialization or replay; a crash inside
an official-checker call remains \textsc{Error}. A valid finite miss marks
unresolved status only under registered variables, bounds, seed, and budget;
global topology feasibility remains open.

\subsection{Replay Verifies Numerical Repair}
\label{sec:method-numerical}

Path A changes only registered continuous parameters. Native Basic tasks
expose resistors in
$[10^2,10^7]~\Omega$, metal-oxide-semiconductor (MOS) widths in
$[10^{-6},5\times10^{-3}]~\mathrm{m}$, and free voltage sources in
$[0,V_{DD}]$. Resistance and width use log space; differential inputs share
one common-mode voltage. Evaluated transient adapters expose registered
resistors over the same resistance range.

Basic search grades each MOS device $m\in\mathcal M$ with an operating-region
loss:
\begin{equation}
\mathcal L_{\mathrm{op}}(\theta)
= \sum_{m\in\mathcal M}\ell_m(\theta),
\end{equation}
\begin{equation}
\ell_m(\theta)=
\left\{
\begin{array}{ll}
0, & m\mbox{ in saturation},\\
V_{\mathrm{OV}}-V_{\mathrm{DS}}+0.05, & m\mbox{ in triode},\\
V_{\mathrm{th}}-V_{\mathrm{GS}}+0.5, & m\mbox{ in cutoff}.
\end{array}
\right.
\label{eq:op-loss}
\end{equation}
The implementation applies the corresponding p-channel MOS (PMOS) polarities.
AnalogTriage uses $\tau$ only after checker
rejection; its value lies 50 times below the smallest categorical offset and
serves as a scoped numerical-zero tolerance. A DC operating point cannot
establish oscillation or hysteresis. The evaluated Complex adapters therefore
optimize checker-facing transient margins for amplitude, peak count, period
variation, output swing, threshold crossings, and hysteresis. Because these
margins already supply the graded search signal, Complex has no independently
registered proxy-feasibility state.

Native Basic search uses a 400-unit solver budget. Transient and external
routes permit 300 exact checker evaluations, with checkpoints at 60, 120, and
300 calls. Measurement errors consume budget; only a checker pass stops search
early. The supplement reports seeds, initialization, population size,
tolerance, and family objectives.

A search-time pass never writes directly into the accepted artifact. The
system materializes the values in the original code or netlist, remeasures any
graded margins, and reruns the same official checker in a fresh process. The system commits only if the replayed checker returns \textsc{Pass}, rejects a
failed replay, and classifies a crash as \textsc{Error}.

\subsection{ProbGen Derives Checker Evidence}
\label{sec:method-probgen}

Repair requires the violated electrical condition and its margin. ProbGen
converts a registered checker into an executable measurement program. It
receives checker source, a deterministic measurement interface,
and an output contract. The input excludes handwritten probe examples and
extracted threshold lists. The program reports its verdict, measurements,
failed criteria, and margins.
Figure~\ref{fig:probgen-workflow} separates the one-time generation and
qualification loop from runtime use. A task contract and fixed measurement
toolbox guide probe generation; only a probe that agrees with the official
checker supplies facts to the repair loop.

Before generation, the official checker labels a disjoint validation set
$\mathcal V_s$ containing passing and failing circuits. Let $\widehat O_s$
denote a full probe's verdict and $\widehat O_s^{\mathrm{DC}}$ a conservative
direct-current (DC) screen. ProbGen freezes a probe only when it satisfies the
registered contract
\begin{equation}
\begin{array}{c}
\forall C_i\in\mathcal V_s,\quad \widehat O_s(C_i)=O_s(C_i),\\[3pt]
\widehat O_s^{\mathrm{DC}}(C_i)\in
    \{\mathsf{FAIL},\mathsf{DEFER}\},\\[2pt]
\widehat O_s^{\mathrm{DC}}(C_i)=\mathsf{FAIL}
    \ \Longrightarrow\ O_s(C_i)=\mathsf{FAIL}.
\end{array}
\label{eq:probe-contract}
\end{equation}
DC screens certify checker-agreeing failures or defer. A static syntax-tree
check restricts imports, file access, and external calls. ProbGen stores
rejected attempts and runs frozen probes deterministically without runtime
model calls.

ProbGen covers the validated device-level families. Handwritten adapters
expose transient margins for Complex tasks, whereas automatic transfer to behavioral
checkers remains unmeasured. Connectivity and operating-point analyses supply
separate evidence. The waveform-image reader stays outside the core policy.

\subsection{Search States Route Fallbacks}
\label{sec:method-fallbacks}

The search state guides the fallback strategy. A Basic Path A-proxy payload reports viable biasing alongside failed functional measurements and asks the model to fix the structure accordingly. A localized edit may suffice in this state. Some task families now include connectivity information in the repair prompt, while the earlier Basic experiments did not use this information. Path B instead reports
the best bounded-search operating point, any measured cutoff or triode devices,
and functional probe facts, then requests a broader bias or topology repair.
Complex Path B follows the same rule with transient margins. The router sends every revision back through the official checker before
another route decision or acceptance.

\section{Experiments}
\label{sec:experiments}

\subsection{Experimental Setup}
\label{sec:eval-setup}

\paragraph{Benchmarks.}
The native AnalogCoder benchmark contains 28 executable circuit
families~\cite{lai2025analogcoder,lai2026analogcoderpro}. Each campaign
samples 20 circuits per family. A prior headroom screen retained five Basic
families (p2, p8, p17, p18, and p20) and three Complex families (p22, p23,
and p28), giving 160 cases for the main comparison. This slice contains one
amplifier (p2), two current mirrors (p8 and p17), two operational amplifiers
(p18 and p20), two oscillators (p22 and p23), and one Schmitt trigger (p28).
The other 20 families form a separate 400-case breadth check. On
PhyChip~\cite{reddy2026phychip},
we use four strict functional tasks that match the repair interface: current
mirror, common-source stage, differential pair, and non-inverting amplifier.
Each task contributes 20 cold starts. We report the compile-only low-dropout
regulator (LDO) L1 task separately.

\paragraph{Systems and protocols.}
AnalogPro denotes the original AnalogCoder-Pro workflow. AnalogTriage adds
checker-aligned repair routing. Codex and Claude Code retain their
native agent harnesses. Independent cold-start and cross-campaign
cohorts support descriptive system comparisons. Candidate-paired studies fix the initial circuit across arms and use exact two-sided McNemar tests~\cite{mcnemar1947,fagerland2013mcnemar}.

\paragraph{Implementation.}
We implement AnalogTriage in
Python.
A task registry defines each family's official checker, continuous
variables, bounds, search objective, seed, and budget. The router runs the
registered differential-evolution adapter, materializes candidate values for
isolated checker replay, and sends path-specific evidence to the coding agent
for the selected fallback. Appendices A and B provide protocol and implementation details.

\paragraph{Metrics and usage.}
The official task checker returns \textsc{Pass} for an accepted circuit,
\textsc{Fail} for a checked rejection, and \textsc{Error} when execution
produces no scientific verdict. The main comparison reports official-checker
pass rate, with \textsc{Error} counted as nonpass; the supplement retains all
three terminal states. For each independent PhyChip cohort, we compute the
session estimator from repeated samples~\cite{chen2021evaluating}:
\begin{equation}
\mathrm{Pass@}k
=1-\prod_{i=0}^{k-1}\frac{n-c-i}{n-i}.
\label{eq:pass-at-k}
\end{equation}
We use \(n=20\) complete cold-start sessions and \(c\) passes in
Equation~\ref{eq:pass-at-k}. Here, \(k\) counts independent session restarts;
each session retains its internal repair iterations and
checker calls. We retain each provider's native token fields because Codex and
Claude apply different cache and reasoning semantics. Repair-stage studies
also report model responses and numerical-search checker calls.

\subsection{System-Level Experimental Results}
\label{sec:main-results}

\begin{table*}[t]
\centering
{\small
\begin{tabular*}{\textwidth}{@{\extracolsep{\fill}}llrrrrrrrrrr@{}}
\toprule
\multicolumn{12}{@{}l}{\textit{A. Native AnalogCoder}} \\
& & \multicolumn{5}{c}{Basic} & \multicolumn{3}{c}{Complex} & & \\
\cmidrule(lr){3-7}\cmidrule(lr){8-10}
System & Backbone & p2 & p8 & p17 & p18 & p20 & p22 & p23 & p28 & Avg. & Tokens \\
\midrule
Claude Code & Claude Sonnet 5
  & 25 & 100 & 100 & 0 & 0 & 90 & 80 & 0 & 49.4 & 38.94M \\
Codex & GPT-5.6 Sol (High)
  & 100 & 100 & 100 & 5 & 15 & 100 & 100 & 10 & 66.3 & 20.26M \\
AnalogPro$^\dagger$ & GPT-5.4-mini
  & 0 & 100 & 40 & 90 & 85 & 36.7 & 78.3 & 70.0 & 62.5
  & 0.942M \\
AnalogPro & GPT-5.6 Sol (High)
  & 100 & 100 & 100 & 100 & 100 & 100 & 100 & 100 & \textbf{100} & 0.827M \\
AnalogTriage & GPT-5.4-mini
  & 100 & 100 & 70 & 100 & 95 & 75 & 95 & 100 & \underline{91.9} & 0.523M \\
AnalogTriage & GPT-5.6 Sol (High)
  & 100 & 100 & 100 & 100 & 100 & 100 & 100 & 100 & \textbf{100} & 0.839M \\
\bottomrule
\end{tabular*}

\smallskip
\setlength{\tabcolsep}{0.8mm}
\begin{tabular*}{\textwidth}{@{\extracolsep{\fill}}lrrrrrrrrrrrr@{}}
\toprule
\multicolumn{13}{@{}l}{\textit{B. PhyChip session reliability}} \\
& \multicolumn{6}{c}{GPT-5.4-mini}
& \multicolumn{6}{c}{GPT-5.6 Sol (High)} \\
\cmidrule(lr){2-7}\cmidrule(l){8-13}
& \multicolumn{2}{c}{Codex}
& \multicolumn{2}{c}{AnalogPro}
& \multicolumn{2}{c}{AnalogTriage}
& \multicolumn{2}{c}{Codex}
& \multicolumn{2}{c}{AnalogPro}
& \multicolumn{2}{c}{AnalogTriage} \\
\cmidrule(lr){2-3}\cmidrule(lr){4-5}\cmidrule(lr){6-7}
\cmidrule(lr){8-9}\cmidrule(lr){10-11}\cmidrule(l){12-13}
Task & P@1 & P@3 & P@1 & P@3 & P@1 & P@3
& P@1 & P@3 & P@1 & P@3 & P@1 & P@3 \\
\midrule
Current mirror
  & 100.0 & 100.0 & 90.0 & 100.0 & 85.0 & 99.9
  & 100.0 & 100.0 & 100.0 & 100.0 & 100.0 & 100.0 \\
Common source
  & 15.0 & 40.4 & 0.0 & 0.0 & 85.0 & 99.9
  & 60.0 & 95.1 & 90.0 & 100.0 & 100.0 & 100.0 \\
Differential pair
  & 10.0 & 28.4 & 0.0 & 0.0 & 5.0 & 15.0
  & 65.0 & 96.9 & 90.0 & 100.0 & 100.0 & 100.0 \\
Non-inverting amplifier
  & 70.0 & 98.2 & 10.0 & 28.4 & 5.0 & 15.0
  & 100.0 & 100.0 & 100.0 & 100.0 & 100.0 & 100.0 \\
\midrule
Strict Avg.
  & 48.8 & 66.8 & 25.0 & 32.1 & 45.0 & 57.5
  & 81.3 & \underline{98.0} & 95.0 & \textbf{100.0} & \textbf{100.0} & \textbf{100.0} \\
LDO (compile only)
  & 95.0 & 100.0 & 20.0 & 50.9
  & 20.0 & 50.9 & 100.0 & 100.0
  & 100.0 & 100.0 & 100.0 & 100.0 \\
\midrule
Strict tokens (80 sessions)
  & \multicolumn{2}{c}{\(\geq\)26.22M}
  & \multicolumn{2}{c}{0.532M}
  & \multicolumn{2}{c}{0.427M}
  & \multicolumn{2}{c}{14.71M}
  & \multicolumn{2}{c}{\(\geq\)0.406M}
  & \multicolumn{2}{c}{0.353M} \\
\bottomrule
\end{tabular*}
}
\caption{Main results. Panel A reports official-checker pass rates in percent
by task on the native AnalogCoder slice. AnalogPro abbreviates
AnalogCoder-Pro. Token totals use a 160-session scale. The \(\dagger\) row
adds 100 Basic sessions to mean complete usage across three 60-session
Complex repeats; omitted VLM usage is reconstructed from exact-input replay
and calibrated tokenization of archived answers.
Panel B reports session Pass@1 and Pass@3 in percent on strict PhyChip tasks.
LDO uses a compile-only checker and remains outside Strict Avg. Token rows use
each provider's original accounting fields, report millions of tokens, and are
not normalized across interfaces. The \(\geq\) symbol marks
lower bounds from missing Codex or provider usage metadata. Errors count as
nonpass.
}
\label{tab:main-system}
\end{table*}

Table~\ref{tab:main-system} shows that gains on native AnalogCoder depend on the baseline’s room for improvement. With GPT-5.4-mini, AnalogTriage improves the
average pass rate over the AnalogPro workflow from 62.5\% to 91.9\%, with the largest gains on p2 and p22. With GPT-5.6 Sol (High), AnalogPro and AnalogTriage both reach the 100\%
checker ceiling. We therefore treat the native results as evidence that routing helps when failures remain, not as evidence of a backbone-independent advantage.

PhyChip leaves more room to see where each workflow fails. With GPT-5.4-mini, performance varies across the strict PhyChip tasks. AnalogTriage reaches 85\% on common-source circuits but only 5\% on differential pairs and non-inverting amplifiers, averaging 45.0\% versus Codex’s 48.8\%. With GPT-5.6 Sol
(High), the two repair workflows are again at or near the ceiling, while Codex still leaves a small gap. A separate 20-family native breadth check also yields near-ceiling pass rates, so it adds little task-level contrast. We report the full task table in Supplement Appendix~D.4. The comparisons in Table~\ref{tab:main-system} are descriptive because each system uses independent cold starts and follows its own protocol.

\subsection{Verified Repair Explains Paired Gains}
\label{sec:paired-repair}

\begin{figure*}[t]
\centering
\includegraphics[width=\textwidth]{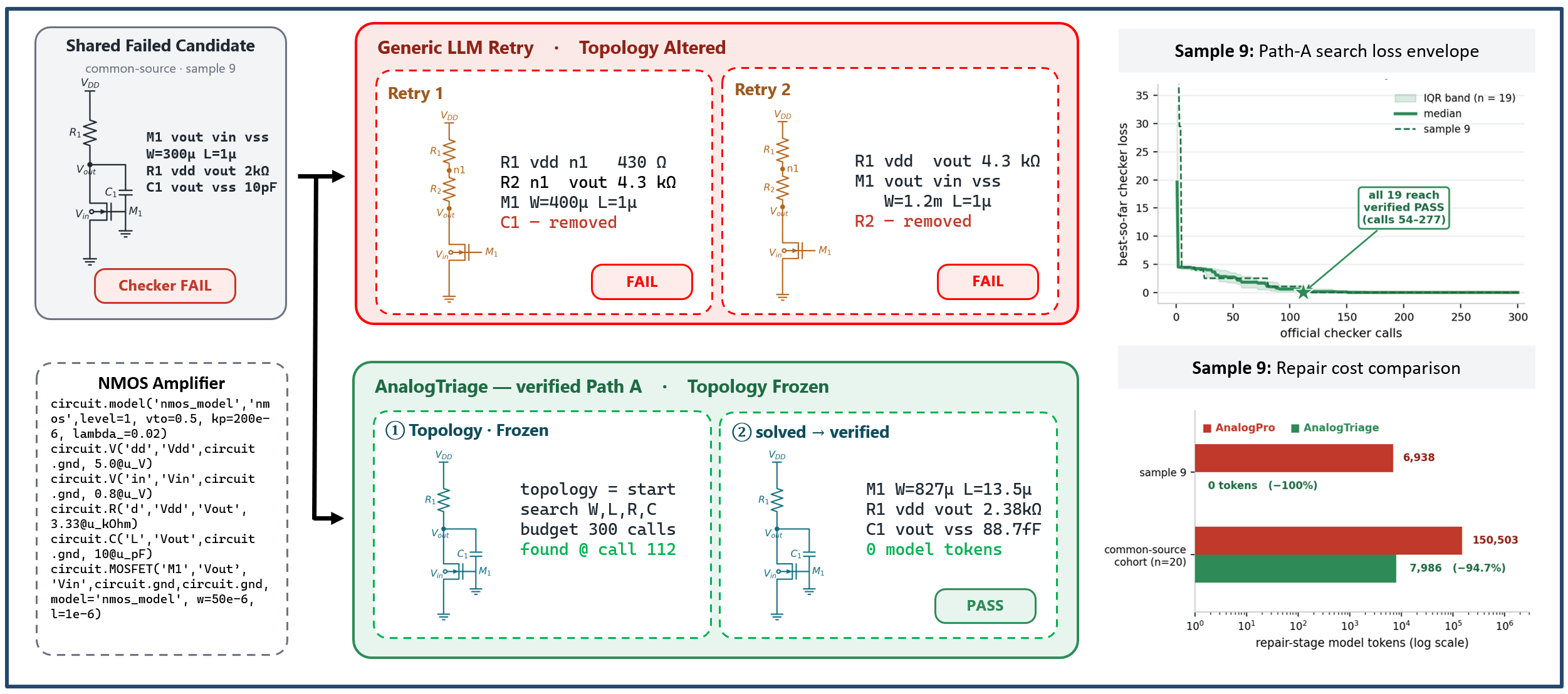}
\caption{\textbf{Path A repairs a checker-failing common-source circuit at
fixed topology.} From the same start, two topology-changing LLM retries remain
nonpassing; AnalogTriage finds and independently verifies passing values.
Insets show the search trajectory and repair-stage token use.}
\label{fig:paired-repair-cost}
\end{figure*}

The candidate-paired GPT-5.4-mini study fixes the initial PhyChip circuit across both arms (Figure~\ref{fig:paired-repair-cost}). This pairing removes start-circuit variation from the comparison. AnalogTriage recovers 20 cases that
AnalogPro does not, with no AnalogPro-only recoveries (38/60 versus 18/60, exact two-sided McNemar $p=1.91\times10^{-6}$). Of the 20 additional passes, 19 come from common-source circuits and one from a current mirror.

The comparison captures the overall effect of numerical search and the subsequent repair decisions. Supplement Appendix D reports the extended paired results for AnalogTriage and AnalogPro.

Replay links this gain to fixed-topology numerical repair. Every AnalogTriage-only case produces a numerical candidate that passes a second
official-checker execution. In an internal Complex population, 24 of 33 routed circuits commit verified values, and all committed cases finish as \textsc{Pass}. Passing values usually appear within 300 calls, but an exhausted budget is only an unresolved search outcome. It does not show
that the starting topology cannot pass.

AnalogTriage uses 92 model responses and 187,315 repair-stage tokens, versus AnalogPro’s 172 and 330,997, while increasing official-checker calls from 86 to 16,769. These counts exclude shared initial generation; Appendix A.2 details checker-call accounting.

\raggedbottom
\paragraph{Case study: Path A repairs values at fixed topology.}
Figure~\ref{fig:paired-repair-cost} traces sample 9 from the paired
common-source cohort. Both arms begin with the same candidate, which the
official checker rejects. The baseline LLM retry loop returns the failed
evaluation to the model and requests another netlist. Across two retries, it
changes the topology twice. The first retry adds a second load resistor and
removes the output capacitor. The second removes that added resistor but does
not restore the capacitor, and both retries remain nonpassing. AnalogTriage
keeps the original devices and connections, searches \(W,L,R,C\), and finds
checker-passing values at call 112 of a 300-call budget. A second
official-checker run verifies the repaired circuit before Path A commits the
values. The two unsuccessful baseline retries consume 6,938 repair-stage model tokens, while this verified value repair uses no model tokens and retains the initial topology.

On the same 60 starts, replacing the checker-aligned objective with a saturation proxy reduces passes from 38 to 21; random search yields 23, and a 60-call budget yields 22. Appendix E.4 reports the component ablations.

\subsection{Evidence Payloads Have Scoped Utility}
\label{sec:probe-payload}

\begin{figure}[!t]
\centering
\makebox[\columnwidth][l]{\includegraphics[width=\columnwidth]{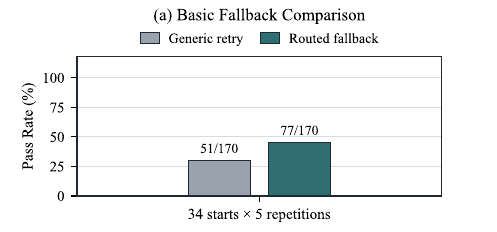}}\par

\vspace{0.1em}
\makebox[\columnwidth][l]{\hspace*{0.0150\columnwidth}\includegraphics[width=0.9008\columnwidth]{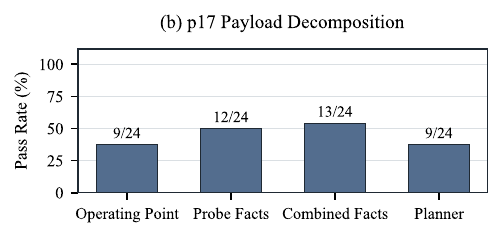}}\par
\caption{\textbf{Search-conditioned fallback improves repair over generic retry.}
(a) 34 paired Basic starts, each repeated five times. (b) Payload comparison on 24 p17 starts. Bars show official-checker pass rates; labels show pass counts.}
\label{fig:probe-payload}
\end{figure}

ProbGen reproduces registered checker verdicts: frozen Basic probes agree on 345/345 qualification records, and external PhyChip probes agree on 73/73. Among 36 initially failing circuits, generated and handwritten probes yield 9 and 10 repairs, respectively. These tests establish verdict fidelity and automated
evidence generation, not numerical fidelity or an independent repair gain. Supplement Appendix C reports the probe-agreement results.

On 34 paired Basic starts, routed fallback achieves 45.3\% passes
versus 30.0\% for generic retry across five repetitions
(Figure~\ref{fig:probe-payload}a; Supplement Appendix E.5).

On p17, probe facts are the strongest single payload (12/24); combining probe
and operating-point facts reaches 13/24, compared with 9/24 for operating-point
facts or planner interpretation.

We isolate the numerical objective on 68 first-checker failures from a fresh four-task PhyChip cohort. Checker-aligned
  search rescues 23 cases,
  compared with 12 for the all-MOS-saturation
  proxy
  (12 checker-aligned-only and one proxy-only;
  exact two-sided McNemar
  $p=0.00342$). Each reported rescue passes an
  isolated official-checker
  replay, with all non-objective settings fixed
  across arms. A separate
  Complex fallback ablation remains inconclusive
  (4/27 with facts alone versus 3/27 with facts plus VLM feedback).
  Supplement Appendix E reports
  the full ablation results.

\section{Conclusion and Future Work}
\label{conclusion}

AnalogTriage introduces failure-aware repair routing for agentic analog-circuit generation. It searches checker-failing candidates at fixed topology, commits
numerical repairs only after isolated official-checker replay, and uses the resulting search state to choose numerical commitment, localized editing, or
broader bias and topology repair. Checker-derived measurements from ProbGen, together with operating-point facts, guide fallbacks while the official checker
remains the sole acceptance criterion.

On 60 candidate-paired PhyChip starts, AnalogTriage raises checker passes from 18 to 38, and each of the 20 additional passes maps to an independently replayed fixed-topology repair. Independent matched-backbone campaigns further show that AnalogTriage hits the checker ceiling on both benchmarks while direct Codex still leaves failures. On both benchmarks, AnalogTriage reports over an order of magnitude fewer provider tokens than direct Codex. Against AnalogPro, AnalogTriage achieves higher pass rates when task headroom remains. With GPT-5.4-mini, its recorded token use is lower on both benchmarks; with GPT-5.6 Sol (High), the two workflows are comparable. ProbGen also reproduces all registered validation verdicts.

With the stronger backbone, both AnalogPro and AnalogTriage pass all eight selected AnalogCoder tasks, leaving no difference in pass rates. Current benchmarks also focus on nominal simulation. Future evaluations should include nonideal device models and process, voltage, temperature, and component-tolerance corners using candidate-independent checkers. To compare numerical and structural repair under fixed budgets, evaluations should report nominal and corner pass rates, along with model usage, checker-call counts, and end-to-end elapsed time. Moreover, the agentic workflows (or skills) in other domains~\cite{zhang2026afl,zhang2026epicco,zhu2026autoseco} and the ideas of world model~\cite{xu2026dream,zhang2026llm} will also be explored to further improve the code quality and efficiency.

\section*{Acknowledgments}
This research is supported by the National Research Foundation, Singapore under the AI Singapore Programme (AISG Award No: AISG3-RPGV-2025-017).

\bibliography{aaai2027}

\end{document}

\maketitle
\raggedbottom
\enlargethispage{-3.13\baselineskip}

\appendix
\renewcommand{\thetable}{S\arabic{table}}
\renewcommand{\thefigure}{S\arabic{figure}}
\renewcommand{\theequation}{S\arabic{equation}}
\renewcommand{\thealgorithm}{S\arabic{algorithm}}

\vspace{-1pt}
\section{Registered Protocols Fix Statistical Units}
\label{app:protocol}

The evaluation uses three statistical units. Independent sessions restart the
complete workflow. Same-start pairs hold the initial circuit bytes fixed
across policies. Conditional pairs start after a registered checker failure
and estimate an intervention on that population.

\subsection{Populations and Interfaces Fix Comparisons}
\label{app:protocol-populations}

The native AnalogCoder benchmark contains 28 executable circuit
families~\cite{lai2025analogcoder,lai2026analogcoderpro}. The headroom
population contains five Basic families (p2, p8, p17, p18, and p20) and three
Complex families (p22, p23, and p28); the other 20 families form the breadth
population. Every family contributes 20 starting circuits.

PhyChip provides checker-owned Simulation Program with Integrated Circuit
Emphasis (SPICE) testbenches~\cite{reddy2026phychip}. The strict population
contains current mirror, common-source stage, differential pair, and
non-inverting amplifier. The primary pair retains the first three tasks and
fixes the round-0 candidate across arms. The compile-only
low-dropout-regulator row remains outside the strict functional aggregate.

\begin{table*}[t]
\centering
\footnotesize
\begin{tabular}{@{}p{0.20\linewidth}p{0.30\linewidth}p{0.18\linewidth}p{0.20\linewidth}@{}}
\toprule
Population & Scope & Unit and count & Use \\
\midrule
Native headroom & Five Basic and three Complex families
& Independent session, \(n=160\) & Main native comparison \\
Native breadth & Other 20 executable families
& Same-start pair, \(n=400\) & Coverage check \\
PhyChip systems & Four strict functional tasks
& Independent session, \(n=80\) per row & System comparison \\
Primary PhyChip pair & Three continuous-bias transistor tasks
& Same-start pair, \(n=60\) & Paired repair comparison \\
Objective ablation & Four tasks after the first checker \textsc{Fail}
& Same-start pair, \(n=68\) & Search-objective effect \\
ProbGen qualification & Four native families and three PhyChip tasks
& Labeled circuit, \(n=345+73\) & Verdict agreement only \\
Basic fallback comparison & Starts after operating-region proxy search
& Same-start pair, \(n=34\), five repetitions & Fallback-policy effect \\
\bottomrule
\end{tabular}
\caption{\textbf{Each population keeps its registered statistical unit.}
Qualification circuits remain outside system scores.}
\label{tab:populations}
\end{table*}

AnalogPro denotes the original AnalogCoder-Pro loop; AnalogTriage adds
Appendix~\ref{app:algorithm}'s router. Direct Codex and Claude Code keep their
native interfaces. Each system row covers its prompt, tools, simulator
interaction, and stopping rule. Matched rows fix the model family. Provider
cohorts remain descriptive unless the registration locks a seed.

The primary pair uses GPT-5.4-mini at temperature 1.0 and permits two repairs
after the shared round-0 candidate. AnalogPro runs its frozen repair loop; Bayesian sizing applies only to functionally correct netlists.
AnalogTriage first runs Appendix~\ref{app:search}'s 300-call search; a verified
Path A ends the unit, while a miss sends Path B evidence to the same model.
The objective ablation includes all 68 \textsc{Fail} outcomes from a fresh
80-candidate cohort, selected before either search. The payload ablation fixes
each Path B candidate and changes only the evidence.

\subsection{Outcomes and Estimators Follow the Unit}
\label{app:protocol-states}

The official checker returns one of three states:
\[
O_s(C)\in\{\mathsf{PASS},\mathsf{FAIL},\mathsf{ERROR}\}.
\]
\textsc{Pass} satisfies the complete checker. \textsc{Fail} is a checked
rejection. \textsc{Error} records no scientific verdict, including parser,
simulator, timeout, and missing-measurement failures. Preflight errors and
searches with no valid checker evaluation remain \textsc{Error}. A valid
search with no pass is a finite-budget miss.

Pass rate maps \textsc{Pass} to one and both other states to zero, while the system-outcome tables retain P/F/E counts. We compute Pass@\(k\) over complete independent
session restarts with the estimator in the main paper~\cite{chen2021evaluating}.
Same-start comparisons report all four paired cells and the exact two-sided
McNemar test~\cite{mcnemar1947,fagerland2013mcnemar}; independent cohorts
receive no paired test. We keep task-level and pooled results separate.
Development and confirmatory cohorts also remain separate.

Token totals retain native provider fields without cross-provider
normalization. In the 60-pair PhyChip study, AnalogTriage makes
16,769 checker calls (16,703 search, 20 replay, 46 post-revision),
versus AnalogPro's 86. Counts exclude shared initial generation;
the original records contain no wall-time field.

\subsection{Registration and Replay Preserve Scope}
\label{app:protocol-integrity}

Each paired campaign registers identities, arms, budgets, state rules, and
endpoints before opening outcomes. Content hashes seal the candidates, task
data, checker qualification, and runner.
Preflight verifies these records; the final audit checks completion,
duplicate identities, pair equality, and replay outputs. Provider transport
failures may use a registered retry only when the failed attempt yields no
model response or scientific verdict. The audit retains the failed attempt.

A Path A write requires three linked artifacts: the search trace, the
materialized candidate, and an isolated official-checker replay. The trace
records the parameter vector, objective measurements, checker calls, seed,
and termination. The replay records the candidate hash and terminal state.
The router commits the materialized candidate only when the replay returns
\textsc{Pass}.

\section{Oracle-First Routing Bounds}
\label{app:algorithm}

The main paper calls the policy oracle-first: the official checker makes every
acceptance decision. AnalogTriage implements it as a checker-governed state
transition. Numerical objectives supply search scores and routing evidence.

\subsection{The Official Checker Precedes Repair}
\label{app:routing}

Let \(C=(T,\theta)\) denote a candidate circuit. \(T\) contains device types
and connections, and \(\theta\) contains the registered continuous values.
The task registry \(R_s\) specifies the official checker \(O_s\), adjustable
fields, bounds, search objective, seed, and call budget. Algorithm
\ref{alg:triage} gives the runtime policy.

The initial checker call prevents the proxy from modifying an accepted
circuit. A checker-valid design may place a device outside saturation, while
an all-saturation operating point may still violate gain, bandwidth, settling,
or current matching. The router consults the proxy only after the official
checker rejects the candidate.

Path A preserves \(T\) and changes only registered values. Path A-proxy
applies to Basic configurations that use the operating-region proxy. It means
that the best candidate has proxy loss below \(10^{-3}\) and still fails the
official checker. For the same Basic configurations, Path B requires proxy loss
at least \(10^{-3}\). For checker-aligned and Complex configurations, Path B
means a valid finite-budget miss under the official-checker-facing objective.
The claim covers the registered variables, bounds, seed, and budget. Global
topology feasibility remains open.

\subsection{Search Budgets Have Two Meanings}
\label{app:search}

\begin{table*}[t]
\centering
\begingroup
\footnotesize
\setlength{\tabcolsep}{4.5pt}
\renewcommand{\arraystretch}{1.08}
\begin{tabular}{@{}
>{\raggedright\arraybackslash}p{0.205\textwidth}
>{\raggedright\arraybackslash}p{0.205\textwidth}
>{\raggedright\arraybackslash}p{0.195\textwidth}
>{\raggedright\arraybackslash}p{0.32\textwidth}
@{}}
\toprule
Configuration & Search signal & Budget semantics & Fixed settings \\
\midrule
Native Basic and proxy-routing workflow
& MOS operating-region loss
& 400-unit iteration schedule
& Seed 0; Sobol population \(2^{\lceil\log_2(14d)\rceil}\);
\(10^{-7}\) tolerance; no polish \\
Primary checker-aligned PhyChip
& Sum of normalized checker-criterion violations
& Exact cap of 300 official-checker calls per route
& Seed \(1000+\) sample index; Latin-hypercube population \(5d\); one worker;
zero tolerances; no polish \\
Objective-only PhyChip ablation
& Checker-aligned loss or MOS operating-region proxy
& Exact cap of 300 calls per arm
& Seed \(2026072600+\) generation ordinal; Latin-hypercube population \(5d\);
one worker; zero tolerances; no polish \\
Native Complex
& Handwritten checker-facing transient margins
& Exact cap of 300 evaluations
& Seed 0; Sobol population \(2^{\lceil\log_2(6d)\rceil}\); tolerances \(-1\);
one worker; no polish; pass-only early stop \\
\bottomrule
\end{tabular}
\endgroup
\caption{\textbf{Search budgets follow the evaluator cost that each
configuration controls.} The Basic proxy uses inexpensive operating-point
evaluations and records SciPy's realized count. Checker-aligned and Complex
routes cap checker-facing evaluations directly.}
\label{tab:search-config}
\end{table*}

Native Basic routing and the saturation-proxy PhyChip studies use SciPy
differential evolution~\cite{storn1997differential} to minimize the same
direct-current (DC) operating-region loss. Their budgets differ, as
Table~\ref{tab:search-config} records. Both expose resistor values, MOS widths,
and eligible voltage sources while keeping device types, nodes, models,
analyses, and unregistered lines fixed. Resistors use
\([10^2,10^7]~\Omega\), MOS widths use
\([10^{-6},5\times10^{-3}]~\mathrm{m}\), and a free voltage source uses
\([0,V_{DD}]\). The implementation searches resistance and width in
base-10 log space. It ties differential inputs to one common-mode variable.

\begin{algorithm}[H]
\caption{Oracle-first repair routing}
\label{alg:triage}
\footnotesize
\begin{algorithmic}[1]
\setlength{\itemsep}{0pt}
\setlength{\parsep}{0pt}
\REQUIRE Candidate \(C=(T,\theta)\), task registry \(R_s\)
\STATE Run extraction and deterministic preflight on \(C\)
\IF{preflight returns \textsc{Error}}
    \RETURN \textsc{Error} with no route claim
\ENDIF
\STATE \(v_0 \leftarrow O_s(C)\)
\IF{\(v_0=\mathsf{PASS}\)}
    \RETURN \(C\) unchanged
\ELSIF{\(v_0=\mathsf{ERROR}\)}
    \RETURN \textsc{Error} with no route claim
\ENDIF
\STATE \(q \leftarrow \mathrm{Search}(C,R_s)\)
\IF{\(q=\mathsf{ERROR}\) or \(q\) contains no valid evaluated candidate}
    \RETURN \textsc{Error} with no route claim
\ENDIF
\IF{\(q\) contains an official-checker pass}
    \STATE Materialize \(C^\star=(T,\theta^\star)\)
    \STATE \(v_r \leftarrow O_s(C^\star)\) in a new checker process
    \IF{\(v_r=\mathsf{PASS}\)}
        \RETURN Path A and commit \(C^\star\)
    \ELSE
        \RETURN \textsc{Error}; keep the original artifact
    \ENDIF
\ENDIF
\STATE \(v_b \leftarrow\) official-checker state stored with
\(q\)'s best candidate
\IF{\(v_b\ne\mathsf{FAIL}\)}
    \RETURN \textsc{Error} with no route claim
\ENDIF
\IF{\(R_s\) registers the Basic operating-region proxy}
    \IF{\(q.\mathcal{L}_{\mathrm{op}}<10^{-3}\)}
        \STATE \(P \leftarrow\) Path A-proxy local-edit payload
    \ELSE
        \STATE \(P \leftarrow\) Path B broader
        bias/topology-repair payload
    \ENDIF
\ELSE
    \STATE \(P \leftarrow\) Path B broader
    bias/topology-repair payload
\ENDIF
\STATE \(C' \leftarrow\) one registered model revision using \(P\)
\STATE Re-enter preflight and \(O_s\) with \(C'\)
\end{algorithmic}
\end{algorithm}

For each MOS device \(m\), the operating-region objective uses
\begin{equation}
\mathcal L_{\mathrm{op}}(\theta)
=\sum_{m\in\mathcal M}\ell_m(\theta),
\end{equation}
\begin{equation}
\ell_m(\theta)=
\left\{
\begin{array}{ll}
0, & \mbox{saturation},\\
V_{\mathrm{OV}}-V_{\mathrm{DS}}+0.05,
& \mbox{triode},\\
V_{\mathrm{th}}-V_{\mathrm{GS}}+0.5,
& \mbox{cutoff}.
\end{array}
\right.
\label{eq:supp-op-loss}
\end{equation}
The implementation reverses the voltage polarities for a p-channel MOS
device. A missing node or failed operating-point run receives a nonzero
penalty. The \(10^{-3}\) route threshold sits 50 times below the smallest
categorical offset in Equation~\ref{eq:supp-op-loss}. It acts as a numerical
zero tolerance after checker rejection.

The Basic solver accepts a nominal budget \(B=400\). For \(d\) registered
dimensions, it sets
\[
N_{\mathrm{iter}}=\max\left(5,
\left\lfloor \frac{400}{5d+1}\right\rfloor\right).
\]
Sobol initialization rounds the nominal \(14d\) population to
\(2^{\lceil\log_2(14d)\rceil}\). Thus, 400 configures the iteration schedule.
The trace stores SciPy's actual function-evaluation count.

The primary PhyChip pair uses a checker-aligned objective and an exact cap of
300 official-checker calls per route. For a lower-bound criterion
\(z\geq a\), an upper-bound criterion \(z\leq b\), and a window
\(a\leq z\leq b\), the objective uses normalized hinge terms:
\begin{equation}
\begin{array}{rcl}
h_{\mathrm{lo}}(z;a,s)&=&\max(0,(a-z)/s),\\
h_{\mathrm{hi}}(z;b,s)&=&\max(0,(z-b)/s),\\
h_{\mathrm{win}}(z;a,b)&=&
h_{\mathrm{lo}}(z;a,b-a)+h_{\mathrm{hi}}(z;b,b-a).
\end{array}
\end{equation}
The task loss sums the registered criterion violations and assigns 25 to a
missing required measurement. The current-mirror objective measures current
match, output resistance, compliance error, and output current. The
common-source objective measures low-frequency gain, high-frequency gain
drop, supply power, and transient settling. The differential-pair objective
measures DC gain, bandwidth loss, power, and low- and high-end
input common-mode gain changes.

The exact-call search uses a Latin-hypercube population of \(5d\), one worker,
zero relative and absolute tolerances, and no polishing. The primary paired
study uses seed \(1000+\) sample index. The objective ablation uses seed
\(2026072600+\) generation ordinal. An official \textsc{Pass} stops the
search. If SciPy converges before it consumes the cap, a deterministic local
sampler fills the remaining calls around the best point. Calls that return
\textsc{Error} consume the cap and remain separate from valid \textsc{Fail}
measurements. A route with no valid measurements returns \textsc{Error}.

Native Complex tasks use task-family transient objectives. Let
\([x]_+=\max(0,x)\), and let \(\mathbf 1\{\cdot\}\) denote an indicator. The
oscillator loss takes amplitude \(A\), peak count \(n\), and period variation
\(v\). The Schmitt loss takes output swing \(S\), rising and falling crossing
indicators \(r,f\), and hysteresis \(H\):
{\footnotesize
\[
\begin{aligned}
\mathcal L_{\mathrm{osc}}={}&
\left[\log_{10}(5\times10^{-6})-\log_{10}(\max(A,10^{-15}))\right]_+ \\
&+[3-n]_+ +3\,\mathbf 1\{n>2,\,v\geq0\}[v-0.2]_+,\\[-2pt]
\mathcal L_{\mathrm{sch}}={}&
\left[(2.5-S)/2.5\right]_+ +(1-r)+(1-f) \\
&+10rf\,\mathbf 1\{H\geq0\}[0.01-H]_+.
\end{aligned}
\]
}
A failed measurement receives the search sentinel \(10^9\). The implementation
fixes the Complex coefficients 3 and 10 and the Basic offsets 0.05 and 0.5 as
heuristic scalings without a calibration sweep. Complex loss ranks candidates
and has no route cutoff. A zero-valued hinge at a strict-inequality boundary
leaves the route unresolved. An official-checker pass alone creates Path A.
Appendix~\ref{app:ablation-objective} reports a development comparison of the
full oscillator criteria.

Complex routes use at most 300 exact evaluations, with diagnostic checkpoints
at 60, 120, and 300 calls, seed 0, and resistor bounds of \(10^2\) to
\(10^7~\Omega\). Sobol initialization gives a population of
\(2^{\lceil\log_2(6d)\rceil}\). Relative and absolute tolerances of \(-1\)
disable convergence-based stopping. Only an official pass ends the search
early. Complex registrations define only Path A and Path B because their
transient margins align with checker-facing functional criteria.

\begin{table*}[t]
\centering
\small
\begin{tabular}{@{}p{0.14\linewidth}p{0.22\linewidth}p{0.26\linewidth}p{0.23\linewidth}@{}}
\toprule
State & Decision evidence & Payload fields & Permitted next action \\
\midrule
Path A
& Search candidate and independent official-checker replay both return
\textsc{Pass}
& Materialized parameter names and values; candidate hash; replay record
& Commit registered continuous values; preserve devices and connections \\
Path A-proxy
& Basic proxy loss below \(10^{-3}\); official checker returns \textsc{Fail}
& Failed functional measurements and signed margins when supplied;
deterministic connectivity findings from the registered structural check
& Revise the structure using the functional measurements \\
Path B, Basic
& Valid bounded search has no verified pass; proxy loss remains at least
\(10^{-3}\)
& Best parameter point; per-device type, region, \(V_{\mathrm{GS}}\),
\(V_{\mathrm{DS}}\), \(V_{\mathrm{th}}\), and overdrive; ProbGen criteria and
margins
& Repair the bias network or change circuit topology; return a complete
candidate \\
Path B, checker-aligned or Complex
& Exact call cap has no verified pass
& Best checker-facing measurements, thresholds, signed violations, call
count, seed, and finite-budget status
& Repair biasing or topology; return a complete candidate \\
\textsc{Error}
& Preflight, measurement, materialization, or checker execution yields no
scientific verdict
& Execution stage, exception class, and available log tail
& Make no feasibility claim; use the registered error policy \\
\bottomrule
\end{tabular}
\caption{\textbf{Each route state carries evidence for one edit scope.}
Path A authorizes only a value commit. The two fallback paths return to
preflight and the official checker after the model produces a complete
candidate.}
\label{tab:payload-schema}
\end{table*}

\subsection{ProbGen Freezes Checker-Agreeing Evidence}
\label{app:probgen}

ProbGen converts checker logic into an executable measurement program for a
registered device-level family. Generation receives the pinned checker
source, the measurement-only toolbox contract, and an output schema. The
generation input excludes handwritten probe code, extracted threshold lists,
formal candidate text, and formal outcomes. The generated program returns a
three-state probe state, measured values, failed criteria, and signed margins.
A positive margin denotes a satisfied criterion.

The toolbox owns simulation. It assembles the isolated device-under-test
testbench, runs ngspice, and returns raw measurements. It never exposes the
official verdict to the generated program. A static abstract-syntax-tree
guard permits only the registered toolbox import plus \texttt{re} and
\texttt{math}. It rejects file access, subprocesses, dynamic evaluation,
introspection, external calls, and network access.

ProbGen runs once per task registration. The official checker first labels a
disjoint corpus with at least three \textsc{Pass}, three \textsc{Fail}, and
zero \textsc{Error} circuits. The generator receives at most five attempts.
After each attempt, validation returns every mismatched criterion and margin.
Exact verdict agreement on the full corpus admits the probe and seals the
probe and corpus hashes. Table~\ref{tab:probe-fidelity} reports both sealed
corpora.

ProbGen emits no facts after a missing marker, hash mismatch, rejected import,
malformed output, or probe \textsc{Error}. Strict runs preserve
\textsc{Error}. Development runs use ordinary checker text. Handwritten
transient adapters cover Complex tasks, whose automatic ProbGen transfer
remains unmeasured.

\subsection{Route States Fix the Edit Scope}
\label{app:payloads}

The router emits structured evidence and a bounded edit instruction. The
registered search state fixes the route before any fallback model call.
Table~\ref{tab:payload-schema} summarizes runtime contracts.

For a Basic Path B payload, the operating-point block names every cutoff or
triode device and reports the measured voltages that determine its region.
The functional block reports each failed checker-derived criterion with its
target and margin. A Path A-proxy payload omits the structural-failure claim
and states that the topology remains biasable. It asks the model to revise the structure using the functional measurements. Registrations
with deterministic connectivity checks may append facts such as a missing
diode connection or an output node with no registered load path.

For checker-aligned PhyChip and Complex routes, the best objective record
already contains functional margins. The payload reports the exact call
count, seed, bounds, and closest violations, then labels the result as a
finite-budget miss. It never states that value repair is impossible.

Every generated revision re-enters extraction, preflight, and the same
official checker. The router may run again if the checker returns
\textsc{Fail} and the protocol retains revision budget. Only the official
checker can end a unit with \textsc{Pass}. All other signals remain advisory.

The payload keeps checker metrics in their original order. Each criterion
carries the measured value, registered target, and signed margin from
Section~\ref{app:probgen}. Deterministic connectivity findings remain separate
from simulated measurements.

\subsection{Prompts Instantiate the Payload Contract}
\label{app:prompts}

Six excerpts show how templates and routing payloads enter model calls.
Brackets mark candidate-specific values or omitted source blocks. The
code repository contains the complete prompts. The Basic Path B excerpt uses revised budget-scoped wording;
the other excerpts preserve the executed wording. Section~\ref{app:search}
records the registered variables, search range, seed, and call cap.

\smallskip
\noindent\begin{minipage}{\linewidth}
\textbf{Generation and generic retry}

\begin{Promptbox}[breakable=false]{Vanilla retry prompt}
\begin{Verbatim}[
  breaklines=true,
  breakanywhere=true,
  breaksymbol={},
  breaksymbolleft={},
  breaksymbolright={}
]
I am encountering an error when running the PySpice code. Below is the error message:
[ERROR]

Identify any structural errors in this circuit's topology (e.g., missing components, incorrect connections) and rewrite the complete corrected code from scratch, with each modification clearly marked and explained in comments.
\end{Verbatim}
\end{Promptbox}
\end{minipage}
\par
\vspace{6pt}

\begin{Promptbox}[breakable=false]{Initial design prompt}
\begin{Verbatim}[
  breaklines=true,
  breakanywhere=true,
  breaksymbol={},
  breaksymbolleft={},
  breaksymbolright={}
]
As you have seen, the output of your designed topology should consist of two tasks:
1. Give a detailed design plan about all devices and their interconnectivity nodes and properties.
2. Write a complete Python code, describing the topology of integrated analog circuits according to the design plan.

Please make sure your Python code is compatible with PySpice.
Please give the runnable code without any placeholders.

Do not write other redundant codes after:
    simulator = circuit.simulator()

[OMITTED TEMPLATE TIPS]

## Question
Design [TASK].
Input node name: [INPUT].
Output node name: [OUTPUT].
\end{Verbatim}
\end{Promptbox}
\vspace{6pt}

\begin{Promptbox}[breakable=false]{ProbGen generation prompt}
\begin{Verbatim}[
  breaklines=true,
  breakanywhere=true,
  breaksymbol={},
  breaksymbolleft={},
  breaksymbolright={}
]
Generate an agreement probe from the official checker below.

## Official checker source
[CHECKER SOURCE]

## Measurement-only toolbox
[TOOLBOX CONTRACT]

Write one self-contained Python module defining:

    def probe(candidate_path: str) -> dict

The returned dict must contain:
- verdict: exactly "PASS", "FAIL", or "ERROR";
- report: a short factual measurement/threshold report;
- margins: continuous signed margins (positive means the criterion passes).

Replicate the checker decision exactly, including strict versus inclusive bounds. Reserve "ERROR" for toolbox or simulator execution failure. Respond with one Python code block.
\end{Verbatim}
\end{Promptbox}

\vspace{\baselineskip}

\noindent\begin{minipage}{\linewidth}
\textbf{Route-specific repair}

\begin{Promptbox}[breakable=false]{Path A-proxy repair prompt}
\begin{Verbatim}[
  breaklines=true,
  breakanywhere=true,
  breaksymbol={},
  breaksymbolleft={},
  breaksymbolright={}
]
exp10 routing result: the current topology CAN be biased (a viable operating point exists), but it fails the functional test. Functional measurements of your circuit:

[FUNCTIONAL MEASUREMENT REPORT]

Fix the structure accordingly (do not only retune values), then rewrite the corrected complete code.
\end{Verbatim}
\end{Promptbox}
\end{minipage}
\par
\vspace{6pt}

\begin{Promptbox}[breakable=false]{Basic Path B repair prompt (revised wording)}
\begin{Verbatim}[
  breaklines=true,
  breakanywhere=true,
  breaksymbol={},
  breaksymbolleft={},
  breaksymbolright={}
]
exp10 routing result: a numerical solver searched the registered device parameters within the specified bounds but found no repair within the budget. The following transistors remained outside saturation in the best search candidate:

[DEVICE NAME AND TYPE]
[REGION, Vgs, Vds, AND Vth]
[CHECKER-ALIGNED FACTS AND MARGINS]

Change the circuit structure so these transistors can be biased into saturation, then rewrite the corrected complete code.
\end{Verbatim}
\end{Promptbox}
\vspace{6pt}

\begin{Promptbox}[breakable=false]{Complex Path B repair prompt}
\begin{Verbatim}[
  breaklines=true,
  breakanywhere=true,
  breaksymbol={},
  breaksymbolleft={},
  breaksymbolright={}
]
exp10 routing result: no oracle-passing resistor assignment was found within this finite search (seed=[SEED], actual calls=[CALLS], valid measurements=[VALID], measurement errors=[ERRORS], resistor bounds 100 ohm to 10 Mohm).

This is budget-scoped evidence that numerical repair was not found, not a proof that the topology is mathematically infeasible.

Original measurements: [ORIGINAL METRICS].
Best measured search candidate: [BEST METRICS].
[TASK-SPECIFIC ORACLE CRITERIA AND EDIT INSTRUCTION]
\end{Verbatim}
\end{Promptbox}

Initial design and retry calls return candidate code. ProbGen returns a
measurement module. Only route-specific calls receive
Table~\ref{tab:payload-schema}'s search evidence; every revision still passes
through preflight and official checking.

\section{Qualification Establishes Checker Fidelity}
\label{app:qualification}

The PhyChip audit fixes the strict task population before model generation
and identifies tasks that support isolated, checker-sensitive execution. A
separate ProbGen audit tests whether each generated probe reproduces its
registered checker's binary verdict. These audits establish executability and
verdict fidelity. Repair effectiveness remains outside both audit estimands.

\subsection{Fifteen PhyChip Tasks Pass Qualification}
\label{app:qualification-phychip}

PhyChip v1 contains 17 level-2 or level-3 rows~\cite{reddy2026phychip}. We
exclude \texttt{tier1-ina-l3-v01} and \texttt{tier2-tia-l3-v01}: their
official checkers admit stored measurement-free passing counterexamples.
Each remaining task must pass four gates. The isolated and restored references
must return \textsc{Pass}; declared value and structural mutations must return
\textsc{Fail} without an execution error; and the candidate policy must reject
injected measurement directives. All 15 eligible tasks pass.

EXT-R015 draws 20 independent \texttt{GPT-5.4-mini} candidates per task,
without retry, routing, or waveform vision. Table~\ref{tab:phychip-qualification}
retains the 37/206/57 aggregate P/F/E profile. Only current mirror,
common-source stage, and differential pair enter the paired repair study.

\begin{table}[t]
\centering
\begingroup
\small
\setlength{\tabcolsep}{2.5pt}
\renewcommand{\arraystretch}{1.05}

\begin{tabular}{@{}p{0.64\columnwidth}cc@{}}
\toprule
\textbf{Qualified task} & \textbf{P/F/E} & \textbf{Paired} \\
\midrule
Inverting amplifier        & 0/19/1  & No  \\
Differential pair          & 0/20/0  & Yes \\
Summing amplifier          & 4/16/0  & No  \\
Non-inverting amplifier    & 1/18/1  & No  \\
Common-source stage        & 0/20/0  & Yes \\
Low-dropout regulator L2   & 1/15/4  & No  \\
Current mirror             & 17/3/0  & Yes \\
Buck converter             & 14/6/0  & No  \\
Low-dropout regulator L3   & 0/13/7  & No  \\
Boost converter            & 0/0/20  & No  \\
Sallen--Key filter         & 0/20/0  & No  \\
Bandgap reference          & 0/16/4  & No  \\
Difference amplifier       & 0/20/0  & No  \\
Voltage level shifter      & 0/0/20  & No  \\
Current-sense amplifier    & 0/20/0  & No  \\
\midrule
\textbf{All 15 tasks}      & \textbf{37/206/57} & \textbf{3} \\
\bottomrule
\end{tabular}
\endgroup

\caption{Qualification results for all 15 eligible PhyChip L2/L3
tasks. P/F/E denotes the numbers of passing, failing, and erroneous
candidates among the 20 EXT-R015 candidates evaluated for each task.
The three paired tasks enter the confirmatory repair cohort; the
remaining tasks have no treatment outcome.}
\label{tab:phychip-qualification}
\end{table}

\subsection{Frozen Probes Reproduce Checker Verdicts}
\label{app:qualification-probes}

Every reported ProbGen probe reproduces its registered checker on a sealed
qualification set. Table~\ref{tab:probe-fidelity} separates native Basic from
PhyChip because they use different checkers and circuit populations.

\begin{table}[t]
\centering
\begingroup
\small
\setlength{\tabcolsep}{2.0pt}
\renewcommand{\arraystretch}{1.05}

\begin{tabular}{@{}p{0.19\columnwidth}p{0.32\columnwidth}rrr@{}}
\toprule
\textbf{Population}
& \textbf{Probe family}
& \textbf{Pass}
& \textbf{Fail}
& \textbf{Agreement} \\
\midrule

Native Basic
& Amplifier
& 130 & 64 & 194/194 \\

Native Basic
& Inverter
& 40 & 6 & 46/46 \\

Native Basic
& Current mirror
& 9 & 8 & 17/17 \\

Native Basic
& Operational amplifier
& 72 & 16 & 88/88 \\

\cmidrule(lr){2-5}
Native Basic
& \textbf{Aggregate}
& \textbf{251}
& \textbf{94}
& \textbf{345/345} \\

\midrule

PhyChip
& Current mirror
& 9 & 10 & 19/19 \\

PhyChip
& Common-source stage
& 7 & 16 & 23/23 \\

PhyChip
& Differential pair
& 4 & 27 & 31/31 \\

\cmidrule(lr){2-5}
PhyChip
& \textbf{Aggregate}
& \textbf{20}
& \textbf{53}
& \textbf{73/73} \\

\bottomrule
\end{tabular}
\endgroup

\caption{Fidelity of the frozen probes on their qualification sets.
The Pass and Fail columns report the composition of the frozen
checker labels. Agreement compares each probe verdict with the
registered official-checker verdict for the same circuit.}
\label{tab:probe-fidelity}
\end{table}

Agreement is exact on the sealed circuits. Its estimands exclude numerical
measurement error and cross-topology transfer. Among 36 initially failing circuits, generated and handwritten probes yield 9 and 10 repairs, respectively; Appendix E keeps
those outcomes outside the agreement denominator. Both audits use
checker-owned testbenches. Timeout, parse, and checker failures remain
\textsc{Error} under Appendix~\ref{app:protocol-states}.

\section{Tasks and Backbones Bound Comparisons}
\label{app:extended-results}

\setcounter{dbltopnumber}{4}
\setcounter{totalnumber}{6}
\renewcommand{\dbltopfraction}{0.95}
\renewcommand{\textfraction}{0.05}

EXT-NUM5 repeats the paired comparison on five adapted PhyChip tasks. Both
arms share 100 round-0 candidates, the model, the initial-generation prompt,
the evaluator, and a two-revision allowance. AnalogTriage adds
checker-in-the-loop search and a route-specific fallback payload. The repair
prompts and evidence differ across arms. The prospectively frozen 60-pair
PhyChip study remains the primary cohort.

\subsection{Five Tasks Show a 20-to-0 Discordance}
\label{app:extended-num5}

The treatment workflow increases official-checker \textsc{Pass} from 26/100
to 46/100. Table~\ref{tab:ext-num5} retains every task row and every paired
cell. Both arms finish all 100 units without an execution \textsc{Error}.
Of the 20 additional passes, 18 come from the common-source stage and two from the non-inverting amplifier.

\begin{table*}[t]
\centering
\small
\setlength{\tabcolsep}{5pt}
\begin{tabular}{@{}lccrrrr@{}}
\toprule
Adapted task
& AnalogPro P/F/E
& Treatment P/F/E
& Both pass
& Treatment only
& AnalogPro only
& Neither \\
\midrule
Current mirror
& 20/0/0
& 20/0/0
& 20 & 0 & 0 & 0 \\
Common-source stage
& 2/18/0
& 20/0/0
& 2 & 18 & 0 & 0 \\
Inverting amplifier
& 4/16/0
& 4/16/0
& 4 & 0 & 0 & 16 \\
Non-inverting amplifier
& 0/20/0
& 2/18/0
& 0 & 2 & 0 & 18 \\
Sallen-Key filter
& 0/20/0
& 0/20/0
& 0 & 0 & 0 & 20 \\
\midrule
All paired starts
& 26/74/0
& 46/54/0
& 26 & 20 & 0 & 54 \\
\bottomrule
\end{tabular}
\caption{\textbf{EXT-NUM5 records a 20-to-0 paired discordance for the combined
treatment.} The treatment joins search and fallback; the frozen 60-pair
PhyChip cohort remains primary. P/F/E denotes official-checker
\textsc{Pass}/\textsc{Fail}/\textsc{Error}; paired columns use same-start
outcomes.}
\label{tab:ext-num5}
\end{table*}

The exact two-sided McNemar test gives \(p=1.907\times10^{-6}\). EXT-NUM5
followed inspection of its source cohort and combines search with fallback.
It supports workflow replication; component-level inference remains outside
scope.

\subsection{Tasks and Backbones Bound Headroom}
\label{app:extended-native}

Table~\ref{tab:native-eight} retains the native eight-task P/F/E outcomes.
Daggered AnalogPro Complex cells pool three complete 20-unit repeats; all
other cells contain 20 sessions.
On p2 and p17, GPT-5.4-mini AnalogTriage passes 20/20 and 14/20, respectively, compared with AnalogPro's 0/20 and 8/20. Both systems pass all 20 p8 sessions with GPT-5.4-mini.

\begin{table*}[t]
\centering
\begingroup
\small
\setlength{\tabcolsep}{2.2pt}
\renewcommand{\arraystretch}{1.08}

\begin{tabular*}{\textwidth}{
    @{\extracolsep{\fill}}
    llcccccccc
    @{}
}
\toprule
\textbf{System}
& \textbf{Backbone}
& \textbf{p2}
& \textbf{p8}
& \textbf{p17}
& \textbf{p18}
& \textbf{p20}
& \textbf{p22}
& \textbf{p23}
& \textbf{p28} \\
\midrule

Claude Code
& Claude Sonnet 5
& 5/15/0
& 20/0/0
& 20/0/0
& 0/17/3
& 0/13/7
& 18/2/0
& 16/4/0
& 0/20/0 \\

Direct Codex
& GPT-5.6 Sol (High)
& 20/0/0
& 20/0/0
& 20/0/0
& 1/13/6
& 3/13/4
& 20/0/0
& 20/0/0
& 2/18/0 \\

\midrule

AnalogPro
& GPT-5.4-mini
& 0/20/0
& 20/0/0
& 8/12/0
& 18/2/0
& 17/3/0
& 22/30/8$^\dagger$
& 47/13/0$^\dagger$
& 42/17/1$^\dagger$ \\

AnalogTriage
& GPT-5.4-mini
& 20/0/0
& 20/0/0
& 14/6/0
& 20/0/0
& 19/1/0
& 15/5/0
& 19/1/0
& 20/0/0 \\

\midrule

AnalogPro
& GPT-5.6 Sol (High)
& 20/0/0
& 20/0/0
& 20/0/0
& 20/0/0
& 20/0/0
& 20/0/0
& 20/0/0
& 20/0/0 \\

\bottomrule
\end{tabular*}
\endgroup

\caption{Native outcomes across circuit families and model backbones.
Each cell reports the numbers of official-checker passes, failures, and
errors (P/F/E). Entries marked with $\dagger$ pool three complete
20-candidate repetitions and therefore contain 60 candidates; all other
entries contain 20 candidates. Each cohort uses its registered interface,
and comparisons between systems are descriptive.}
\label{tab:native-eight}
\end{table*}

\begin{table*}[t]
\centering
\begingroup
\small
\setlength{\tabcolsep}{2.8pt}
\renewcommand{\arraystretch}{1.08}

\begin{tabular*}{\textwidth}{
    @{\extracolsep{\fill}}
    llcccccc
    @{}
}
\toprule
\textbf{System}
& \textbf{Backbone}
& \textbf{CM}
& \textbf{CS}
& \textbf{DP}
& \textbf{NIA}
& \textbf{Strict total}
& \textbf{LDO}$^\ast$ \\
\midrule

Direct Codex
& GPT-5.4-mini
& 20/0/0
& 3/17/0
& 2/18/0
& 14/6/0
& 39/41/0
& 19/1/0 \\

AnalogPro
& GPT-5.4-mini
& 18/2/0
& 0/20/0
& 0/20/0
& 2/18/0
& 20/60/0
& 4/16/0 \\

AnalogTriage
& GPT-5.4-mini
& 17/3/0
& 17/3/0
& 1/19/0
& 1/19/0
& 36/44/0
& 4/16/0 \\

\midrule

Direct Codex
& GPT-5.6 Sol (High)
& 20/0/0
& 12/8/0
& 13/7/0
& 20/0/0
& 65/15/0
& 20/0/0 \\

AnalogPro
& GPT-5.6 Sol (High)
& 20/0/0
& 18/0/2
& 18/0/2
& 20/0/0
& 76/0/4
& 20/0/0 \\

AnalogTriage
& GPT-5.6 Sol (High)
& 20/0/0
& 20/0/0
& 20/0/0
& 20/0/0
& 80/0/0
& 20/0/0 \\

\bottomrule
\end{tabular*}
\endgroup

\caption{PhyChip outcomes across model backbones, circuit tasks, and
execution protocols. Each cell reports the numbers of passes, failures,
and errors (P/F/E). Strict totals aggregate the four electrical-checker
tasks: current mirror (CM), common-source stage (CS), differential pair
(DP), and non-inverting amplifier (NIA). AnalogPro rows combine
three-task transfers with frozen NIA fills. The low-dropout regulator
(LDO), marked with $^\ast$, uses compile-only evaluation and is excluded
from the strict totals. Cross-system comparisons are descriptive.}
\label{tab:phychip-backbone}
\end{table*}

\begin{table*}[!t]
\centering
\begingroup
\small
\renewcommand{\arraystretch}{0.92}
\setlength{\tabcolsep}{3.5pt}

\begin{tabular*}{0.90\textwidth}{
    @{\extracolsep{\fill}}
    lcc
    @{\hspace{2.5em}}
    lcc
    @{}
}
\toprule
\multicolumn{3}{c}{\textbf{Basic families}}
&
\multicolumn{3}{c}{\textbf{Complex families}} \\
\cmidrule(lr){1-3}
\cmidrule(lr){4-6}

\textbf{Task}
& \textbf{Formal}
& \textbf{Checker text}
& \textbf{Task}
& \textbf{Formal}
& \textbf{Checker text} \\
\midrule

p1  & 20 / 0 / 0 & 20 / 0 / 0
& p9  & 20 / 0 / 0 & 20 / 0 / 0 \\

p3  & 20 / 0 / 0 & 20 / 0 / 0
& p10 & 20 / 0 / 0 & 20 / 0 / 0 \\

p4  & 20 / 0 / 0 & 20 / 0 / 0
& p11 & 20 / 0 / 0 & 20 / 0 / 0 \\

p5  & 20 / 0 / 0 & 20 / 0 / 0
& p12 & 20 / 0 / 0 & 20 / 0 / 0 \\

p6  & 20 / 0 / 0 & 20 / 0 / 0
& p13 & 18 / 2 / 0 & 19 / 1 / 0 \\

p7  & 20 / 0 / 0 & 20 / 0 / 0
& p19 & 19 / 0 / 1 & 18 / 0 / 2 \\

p14 & 20 / 0 / 0 & 20 / 0 / 0
& p24 & 20 / 0 / 0 & 20 / 0 / 0 \\

p15 & 20 / 0 / 0 & 20 / 0 / 0
& p25 & 20 / 0 / 0 & 20 / 0 / 0 \\

p16 & 20 / 0 / 0 & 19 / 1 / 0
& p26 & 20 / 0 / 0 & 20 / 0 / 0 \\

p21 & 15 / 4 / 1 & 16 / 4 / 0
& p27 & 19 / 1 / 0 & 20 / 0 / 0 \\

\midrule

\textbf{Total}
& \textbf{195 / 4 / 1}
& \textbf{195 / 5 / 0}
& \textbf{Total}
& \textbf{196 / 3 / 1}
& \textbf{197 / 1 / 2} \\

\bottomrule
\end{tabular*}
\endgroup

\caption{Breadth results across 20 Basic and Complex circuit families.
Formal denotes the registered workflow, whereas Checker text denotes the
same-start retry. Entries report functional passes, functional failures,
and execution errors (P/F/E). Interrupted attempts are excluded from the
400 frozen candidates evaluated per workflow.}
\label{tab:native-breadth}
\end{table*}

\subsection{PhyChip Separates Backbone Outcomes}
\label{app:extended-backbone}

Table~\ref{tab:phychip-backbone} reports four strict electrical tasks: current
mirror (CM), common-source stage (CS), differential pair (DP), and
non-inverting amplifier (NIA), with 20 sessions each. Each AnalogPro row
combines a registered three-task transfer with a frozen NIA fill. The
compile-only low-dropout-regulator (LDO) endpoint stays outside the strict
total. The four GPT-5.6 Sol (High) AnalogPro nonpasses are provider-transport
\textsc{Error} outcomes. We measured no Claude Code PhyChip cohort.

\subsection{Breadth Tasks Reach a Shared Ceiling}
\label{app:extended-breadth}

Table~\ref{tab:native-breadth} compares both workflows on the same 400
round-0 circuits with a three-attempt GPT-5.4-mini budget. It retains every
task row and terminal state. Paired cells are 388 both-pass, three
formal-only, four checker-text-only, and five neither (exact \(p=1.0\)),
confirming a shared ceiling.

This section separates paired inference from
cross-protocol headroom. EXT-NUM5's 20 discordant pairs occur in two task
families. Tables~\ref{tab:native-eight} and~\ref{tab:phychip-backbone} remain
descriptive because their task populations and execution interfaces differ.
The breadth cohort supplies a ceiling check: 388/400 starts pass under both
workflows, and its seven discordant pairs split three to four. EXT-NUM5 uses
a different task population, so the two aggregates answer different questions.

\FloatBarrier
\twocolumn[{%
\begin{center}
{\small
\setlength{\tabcolsep}{3.2pt}
\textit{(a) Basic fallback comparison: 34 paired starts, five repetitions}\\[2pt]
\begin{tabular*}{\textwidth}{@{\extracolsep{\fill}}lrr@{}}
\toprule
Fallback & Pass/170 & Pass rate \\
\midrule
Generic retry & 51 & 30.0\% \\
Routed fallback & 77 & 45.3\% \\
\bottomrule
\end{tabular*}

\vspace{3pt}
\textit{(b) p17 payload decomposition; pairs compare each row with the
combined payload}\\[2pt]
\begin{tabular*}{\textwidth}{@{\extracolsep{\fill}}lrrrrrr@{}}
\toprule
Payload & Pass/24 & Main-runner tokens & Both & Combined only
& Row only & Neither \\
\midrule
Operating point & 9/24  & 155,392 & 5 & 8 & 4 & 7 \\
Probe facts     & 12/24 & 145,994 & 8 & 5 & 4 & 7 \\
Combined facts  & 13/24 & 144,142 & N/A & N/A & N/A & N/A \\
Planner         & 9/24  & 146,033$^\ast$ & 4 & 9 & 5 & 6 \\
\bottomrule
\end{tabular*}
}
\captionof{table}{\textbf{Fallback and payload comparisons.}
Panel (a) compares routed fallback with generic retry on 34 paired Basic
starts, each repeated five times. Panel (b) decomposes the p17 payload. Token counts cover repair calls
after the shared round-0 input. The planner count omits its extra provider
call, marked by the asterisk.}
\label{tab:payload-outcomes}

\vspace{8pt}

{\small
\setlength{\tabcolsep}{3.0pt}
\begin{tabular}{@{}p{0.17\textwidth}p{0.21\textwidth}
p{0.24\textwidth}p{0.12\textwidth}p{0.17\textwidth}@{}}
\toprule
Study & Population and change & Outcome & Paired test & Claim boundary \\
\midrule
Complex \(2\times2\) factorial
& 27 frozen Complex B units; transient facts and waveform VLM
& None 9/27, VLM 9/27, facts 14/27, both 11/27
& Facts versus none: 5 both, 9 facts only, 4 none only, 9 neither;
  \(p=0.267\)
& Facts give a directional result on this development population. \\
\addlinespace
Corrected hard-B VLM
& Nine corrected hard-B starts with three repeats; facts versus facts plus VLM
& 4/27 versus 3/27; 1 both, 3 facts only, 2 VLM only, 21 neither
& \(p=1.0\)
& Waveform VLM adds no measured gain after facts. \\
\addlinespace
Raw transient text
& 60 frozen Complex starts; raw text versus facts plus VLM
& 51/60 versus 54/60; 51 both, 0 raw only, 3 facts-plus-VLM only, 6 neither
& \(p=0.25\)
& Representation and VLM change together, so the row identifies neither
  component. \\
\addlinespace
AC retry
& Opamp and amplifier selected failures; checker text versus AC facts
& Opamp 6/20 versus 6/20; amplifier 0/21 versus 0/21
& No paired test reported
& The panels show no recovery gain from AC facts. \\
\bottomrule
\end{tabular}
}
\captionof{table}{\textbf{Auxiliary-input studies bound component claims.} Counts
preserve each registered population. Exact tests use same-start binary
outcomes when the sealed audit reports them.}
\label{tab:boundary-ablations}
\end{center}
\vspace{4pt}
}]

\section{Ablations Support Checker Alignment}
\label{app:ablations}

Controlled ablations support the checker-aligned numerical objective. The
fallback study compares routed repair with generic retry on paired Basic
starts; a separate panel decomposes the p17 payload. Other studies test waveform vision-language
model (VLM) feedback and alternating-current (AC) retry evidence.

\subsection{Search-Objective and Budget Checks}
\label{app:ablation-objective}

The objective-only study isolates the numerical loss on 68 fresh
official-checker failures. A source campaign first produced 12
\textsc{Pass} and 68 \textsc{Fail} candidates across four PhyChip tasks.
The registration then selected every failure before either search outcome
existed. It fixed candidate identity, search space, seed, and call cap. It
also fixed the acceptance and independent replay rules. The two arms differ
only in the checker-aligned loss or the all-MOS-saturation proxy.

\begin{figure}[H]
\centering
\includegraphics[width=\columnwidth]{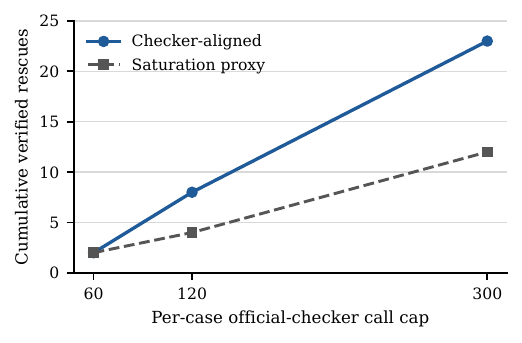}
\caption{\textbf{Checker alignment adds rescues beyond 60 calls.}
Counts are cumulative over 68 failures; a cap miss remains unresolved.}
\label{fig:objective-frontier}
\end{figure}

Figure~\ref{fig:objective-frontier} shows the search frontier. Both objectives
rescue two candidates by 60 calls. At 120 calls, the checker-aligned loss
reaches eight rescues and the proxy reaches four. Their final counts at 300
calls are 23 and 12. The paired cells contain 11 both-pass, 12
checker-aligned-only, one proxy-only, and 44 neither outcomes. The exact
two-sided McNemar test gives \(p=0.00342\).

The checker-aligned arm uses 17,341 official-checker search calls, compared
with 18,399 for the proxy arm. Both objectives leave every differential-pair
and non-inverting-amplifier failure unresolved. The experiment therefore
identifies the search-objective effect under its fixed protocol, while the
complete routing workflow remains outside the comparison.

On the same p22 and p23 development panels, the full oscillator objective
raised verified repair from 6/11 to 7/11 and from 1/5 to 2/5, respectively,
over amplitude-only search. Both added repairs passed the complete checker.
This comparison supports criterion coverage alone.

The Basic campaigns retained the existing \(B=400\) schedule; no budget sweep
selected it. Under the fixed \(10^{-3}\) threshold, historical validation
preserved route labels on eight genuine p17 failures plus Path~A examples
across relevant serial and parallel solver configurations. A development
stress check reran seven p17 Path~B cases at budget 800 with two seeds; all
seven remained Path~B on that panel.

For Complex, a purposive six-case, seed-0 calibration produced three verified
repairs by call 60 and four by call 120; the count stayed four through call
300. This panel could not certify a 120-call cap. Fresh validation retained
300 calls: 33 routed cases produced 21 verified repairs by call 60, 22 by call
120, and 24 by call 300. The two post-120 repairs support the 300-call final
cap for a Path~B label; every cap miss remains budget-scoped.

\subsection{Fallback and Payload Comparisons}
\label{app:ablation-payload}

Table~\ref{tab:payload-outcomes}(a) reports 77/170 passes for routed fallback
versus 51/170 for generic retry on 34 paired Basic starts, each repeated
five times. Appendix~\ref{app:fallback-comparison} reports the protocol
and paired uncertainty.

On p17,
probe facts are the strongest single payload (12/24), and combined facts
reach 13/24. The planner total omits one provider call. A separate implementation comparison yields 9/36 repairs with
generated probes and 10/36 with handwritten probes, excluding
six initially passing circuits per arm.

\subsection{Auxiliary Studies Bound Component Claims}
\label{app:ablation-boundaries}

Table~\ref{tab:boundary-ablations} collects the studies that bound stronger
component claims. Each row retains its own population and intervention. We
omit the twenty-family breadth tie because
Table~\ref{tab:native-breadth} already reports its complete paired result.

The VLM and AC rows show no recovery gain on their registered panels. Neither
panel tests operating-point facts. Table~\ref{tab:payload-outcomes} reports
those facts within the selected p17 payload decomposition. These studies
provide no action-specific result for local editing or structural regeneration.

\subsection{Search-Component Ablations on the Primary Cohort}
\label{app:ablation-primary}

Table~\ref{tab:primary-component-ablations} reports search-component
ablations on the same 60 PhyChip starts as the primary paired study.
The objective and random-search variants retain the 300-call cap
and registered parameter bounds; the budget variant reduces the
cap to 60 calls.

\begin{table}[H]
\centering
\small
\setlength{\tabcolsep}{5pt}
\begin{tabular}{@{}lr@{}}
\toprule
Configuration & Pass/60 \\
\midrule
Full AnalogTriage & \textbf{38} \\
Without numerical search (AnalogPro) & 18 \\
Saturation-proxy objective & 21 \\
Random search & 23 \\
60-call search budget & 22 \\
AnalogPro with six revisions & 22 \\
\bottomrule
\end{tabular}
\caption{Search-component ablations on the primary paired cohort.
All rows report final official-checker passes.}
\label{tab:primary-component-ablations}
\end{table}
Extending AnalogPro to six revisions yields 22/60 passes with
468 model calls, compared with 38/60 and 92 calls for AnalogTriage.

With the same checker-aligned search, AnalogTriage and search
followed by plain AnalogPro retry each pass 193/300 runs across
five repetitions of the 60 starts. Both PhyChip variants omit
ProbGen facts and use Path~B for every search miss.

In the primary cohort, paired pass-rate differences
(95\% Newcombe CIs) are $+0.95\ [0.70,0.99]$ for CS,
$+0.05\ [-0.13,0.24]$ for CM, and $0\ [-0.16,0.16]$ for DP. Out of 43 initially failing circuits, AnalogTriage repaired 21 compared to 1 for AnalogPro, corresponding to a success-rate difference of $+0.47\ [0.29,0.61]$.
\subsection{Search-Conditioned Fallback Versus Generic Retry}
\label{app:fallback-comparison}

We compare routed fallback with generic retry after
operating-region proxy search on 34 paired Basic starts,
each repeated five times (Table~\ref{tab:payload-outcomes}a).
Routed fallback improves the pass rate by 15.3 percentage
points (95\% start-clustered CI: 7.6--23.5;
Holm-adjusted \(p=0.0016\)).

\FloatBarrier

\bibliography{aaai2027}